\documentclass[11pt]{article}
\usepackage[margin=1.1in]{geometry}
\usepackage{amsmath,amssymb,amsthm,mathtools}
\usepackage{graphicx}
\usepackage{booktabs}
\usepackage{natbib}
\usepackage[colorlinks=true,linkcolor=blue,citecolor=blue,hyperfootnotes=false]{hyperref}
\usepackage{flafter}
\usepackage{setspace}

\newtheorem{theorem}{Theorem}
\newtheorem{proposition}{Proposition}
\newtheorem{lemma}{Lemma}

\theoremstyle{remark}
\newtheorem{remark}{Remark}
\newtheorem{assumption}{Assumption}

\newcommand{\E}{\mathbb{E}}
\newcommand{\R}{\mathbb{R}}
\newcommand{\Pcal}{\mathcal{P}}
\newcommand{\Lcal}{\mathcal{L}}
\newcommand{\len}{\operatorname{len}}
\newcommand{\TSP}{\operatorname{TSP}}
\newcommand{\dd}{d_1}
\newcommand{\diam}{\operatorname{diam}}
\newcommand{\SyntheticMeanDur}{41.7}
\newcommand{\SyntheticUtilization}{93}
\newcommand{\SyntheticMaxDur}{44.99}

\newcommand{\SyntheticFleetMean}{26.7}
\newcommand{\SyntheticFleetSD}{1.2}
\newcommand{\SyntheticRawFleetMean}{26.5}
\newcommand{\SyntheticRawFleetSD}{0.9}
\newcommand{\SyntheticCANaive}{18.6}
\newcommand{\SyntheticCATwo}{26.5}
\newcommand{\SyntheticCAChord}{24.0}
\newcommand{\SyntheticNaiveUnder}{30}
\newcommand{\SyntheticTwoDiff}{1}
\newcommand{\SyntheticChordBelow}{10}
\newcommand{\SyntheticReplications}{8}
\newcommand{\SyntheticRouteCount}{212}

\newcommand{\HKRho}{1.426}

\newcommand{\HKPGammaPten}{0.05}
\newcommand{\HKPGammaPninety}{0.43}

\newcommand{\HKSGammaPten}{0.07}
\newcommand{\HKSGammaPninety}{0.52}

\title{Asymptotic Scaling of Planar Covering Routes}
\author{Wenbo Fan\thanks{The author found these results with Claude, beginning with Fable in May. After months of study, the author still does not fully understand them, yet the rapid shift in research practice prompted this early release. All theoretical results in this paper (theorems, propositions, lemmas, and remarks) have been formalized and verified in Lean~4 with no \texttt{sorry} or custom axioms (\url{https://github.com/wbfan1981/covering-route-lean}). These verified results may prove useful to other researchers and their AI agents. The author will continue updating this preprint.}\\[0.5em]
\small Department of Electrical and Electronic Engineering, The Hong Kong Polytechnic University,\\
\small Hung Hom, Kowloon, Hong Kong SAR\\
\small E-mail: \texttt{wenbo.fan@polyu.edu.hk}}

\date{\today}

\begin{document}
\maketitle

\begin{abstract}
Planners often estimate a vehicle route before its stops are known. The classical BHH law says that, for a fixed set of $n$ random demand points in area $A$, the shortest tour grows like $\beta\sqrt{An}$. Covering routes are different: the vehicle visits stops chosen to put every demand within a walking distance $c$, so the visited stops are optimized, not an independent sample.

We prove a corresponding square-root law when the number of demands and the walking distance scale together, with $nc^2/A\to\gamma$. The normalized minimum cost of a covering route then converges to a universal function $\varphi_\kappa(\gamma)$; the stop price is $\kappa c$. At the sparse end this recovers the BHH tour. At the dense end its exact constant is $G(\kappa)=g(\kappa/2)$, where $G(1)=(3+\sqrt5)/4$; that geometry comes from the prior covering-path work of Zeng--Chopra--Smilowitz. A localization result extends the law in expectation and in probability to regular non-uniform demand densities.

Using a stated feasible heuristic, a curve calibrated only on uniform instances predicts non-uniform test densities within $2.7\%$ relative error. In a synthetic fleet-sizing study, the raw first-order limit undersizes the duration-feasible simulated fleet by $30\%$, whereas an empirical $n^{-1/2}$ finite-size correction closes the gap to $1\%$; a directed-network scenario in Sha Tin illustrates the same planning workflow while flagging that operational validation requires observed fleet data.
\end{abstract}

\section{Introduction}\label{sec:intro}

Transportation planners often need a route length before the route itself is known. The best-known estimate is the Beardwood--Halton--Hammersley (BHH) square-root law \citep{BHH59}: a shortest tour through $n$ independent random points in area $A$ has length about $\beta\sqrt{An}$. One metric-dependent constant $\beta$ then serves many instances \citep{Figliozzi09,HaimovichRK85}.

Covering routes ask a different question. The vehicle does not visit the demand points; it visits stops chosen so that every demand is within a prescribed walking distance $c$. School buses are the canonical case. Because the stops are optimized, they are not an independent sample. Resampling them as if they were independent is therefore unjustified.

\subsection{Related work}\label{sec_lit_gap}

Three literatures meet here. First, probabilistic Euclidean optimization established the classical BHH law for the traveling salesman problem (TSP) \citep{BHH59}, built subadditive-functional and boundary-repair machinery \citep{Steele81,Yukich98}, proved sharp concentration \citep{RheeTalagrand89}, and analyzed capacitated routing jointly with demand size \citep{HaimovichRK85}. Second, continuous approximation (CA) methods integrate local route formulas over spatial zones \citep{Daganzo84,Newell86,Daganzo05,Ansari18}, but their BHH formulas assume independent visited points. Third, covering-route models include covering salesman and tour problems \citep{CurrentSchilling89,Gendreau97}, close-enough TSP and TSP with neighborhoods \citep{ArkinHassin94,DumitrescuMitchell03}, and lawnmowing \citep{ArkinFeketeMitchell00}; \citet{ZengChopraSmilowitz19} analyzed dense hard-radius covering paths, and \citet{CarlssonJia15} studied related mean-distance facility models.

Two gaps remain. Existing CA formulas for covering systems presume independent stops, which fails when stops are jointly optimized. Conversely, deterministic dense-cover bounds treat only the large-radius extreme and provide no finite-intensity probabilistic law. We close both gaps for the joint regime $nc^2/A\to\gamma$, in which demand count and walking radius scale together.

\subsection{Contributions}\label{sec:contrib}
\begin{enumerate}
  \item \emph{Homogeneous scaling law and regime limits (Sections~\ref{sec:model}--\ref{sec:theory}).} Exact scaling reduces the problem to one dimensionless intensity $\gamma=nc^2/A$ (Lemma~\ref{lem:scaling}). For any stop-price ratio $\kappa\ge0$, Theorem~\ref{thm:main} proves that normalized cost converges to a finite positive limit $\varphi_\kappa(\gamma)$ in expectation and almost surely, without assuming scale homogeneity at fixed radius. Propositions~\ref{prop:sparse} and~\ref{prop:dense} identify both ends: the sparse limit recovers rectilinear BHH (with a proved initial cost rise for $\kappa>2$), and the dense limit attains the exact covering-path constant of \citet{ZengChopraSmilowitz19}.
  \item \emph{Non-uniform localization (Section~\ref{sec:nonuniform}).} Theorem~\ref{thm:nonuniform} extends the limit to regular non-uniform densities in expectation and in probability through a local-intensity integral; almost-sure convergence for the nested binomial sample remains open.
  \item \emph{Finite-size correction and fleet sizing (Sections~\ref{sec:numerics} and~\ref{sec:twoterm}--\ref{sec:hkcase}).} Using a stated feasible heuristic, we calibrate an empirical $n^{-1/2}$ correction and build a duration-constrained fleet-sizing workflow. The correction reduces a $30\%$ asymptotic undersizing bias to $1\%$ in synthetic simulation, and a directed street-network scenario in Sha Tin illustrates the workflow without claiming operational validation.
\end{enumerate}

\section{Model and scaling regimes}\label{sec:model}

\subsection{The covering-route problem}

We work under the rectilinear ($\ell_1$) metric $\dd$ on the plane; other planar norms change constants without altering the scaling framework (Remark~\ref{rem:euclidean}). Let $Q\subset\mathbb R^2$ be an axis-aligned square, written $Q=q+[0,s]^2$, and let $F\subset Q$ be a finite set of demands.

A \emph{feasible solution} is a finite stop set $S$ and a closed tour $T$ visiting every stop, such that every demand is within radius $c$ of some stop:
\begin{equation}
\min_{y\in S} \dd(x,y)\le c \qquad \text{for all }x\in F.
\end{equation}
The cost is travel length plus a stop price $a$:
\begin{equation}\label{eq:functional}
\Lcal_{c,a}(F;Q)=\min_{(S,T)\ \mathrm{feasible}}\ \{\len(T)+a|S|\},
\qquad \Lcal_{c,a}(\varnothing;Q)=0.
\end{equation}
For finite $F$ the minimum exists (Appendix~\ref{app:main}). When $a=0$, ties are broken by choosing a minimum number of stops.

We write the stop price as $a=\kappa c$, with fixed $\kappa\ge0$ (Assumption~\ref{ass:kappa}). This is bookkeeping, not a restriction: it gives the problem one length scale.

\begin{assumption}\label{ass:kappa}
The stop cost scales with the coverage radius: $a=\kappa c$ for fixed $\kappa\in[0,\infty)$.
\end{assumption}

\subsection{Why one recalibrated BHH constant is not enough}

The number of stops $k$ is chosen by the optimizer, so the cost is not simply $\beta\sqrt{Ak}$ with an adjusted $\beta$. Lemma~\ref{lem:scaling} shows that the cost depends on $(n,c,A)$ through $\gamma=nc^2/A$. The sparse and dense ends also require different constants, including the factor-two contrast in Remark~\ref{rem:lexmin}. One constant cannot reproduce both ends.

\subsection{The joint regime}
Rescaling spatial coordinates by $\sqrt{n/A}$ turns $n$ demands in area $A$ into a unit-density sample on $[0,\sqrt n]^2$ with a rescaled radius $r_n=c\sqrt{n/A}$.

\begin{lemma}[Scaling reduction]\label{lem:scaling}
For all $\alpha>0$, $\Lcal_{\alpha c,\alpha a}(\alpha F;\alpha Q)=\alpha\Lcal_{c,a}(F;Q)$. Consequently, with $\alpha=\sqrt{n/A}$,
\begin{equation}\label{eq:reduction}
\frac{L_n}{\sqrt{An}}=\frac1n\Lcal_{r_n,\kappa r_n}(\tilde X_1,\dots,\tilde X_n;[0,\sqrt n]^2),
\qquad r_n=c\sqrt{n/A},
\end{equation}
where $\tilde X_i=\alpha(X_i-q)$ for $Q=q+[0,\sqrt A]^2$, so the points $\tilde X_i$ are independent and uniform on $[0,\sqrt n]^2$.
\end{lemma}

If $nc^2/A\to\gamma$, then $r_n\to\sqrt\gamma$. In these rescaled coordinates, the problem has unit demand density, limiting radius $r=\sqrt\gamma$, and a growing window $[0,\lambda]^2$. Its normalized expected cost defines the thermodynamic limit
\begin{equation}\label{eq:mu}
\mu(r,a)=\lim_{\lambda\to\infty}\frac1{\lambda^2}\E\Lcal_{r,a}(\Pcal\cap[0,\lambda]^2;[0,\lambda]^2),
\end{equation}
where $\Pcal$ is a unit-intensity planar Poisson process. Because $\Lcal_{r,a}$ is not scale-homogeneous at fixed $(r,a)$, existence of the limit \eqref{eq:mu} does not follow from standard BHH scaling; we prove it directly in Theorem~\ref{thm:main}.

\section{Main results}\label{sec:theory}
We now connect the rescaled Poisson limit \eqref{eq:mu} back to the finite-sample covering-route cost $L_n$.

\begin{theorem}[A BHH analogue for covering routes]\label{thm:main}
Let $X_1,\dots,X_n$ be independent uniform points on a square $Q$ of area $A$, and let $c=c_n$ and $a=\kappa c_n$ satisfy $nc_n^2/A\to\gamma\in(0,\infty)$. Write $F_n=\{X_1,\dots,X_n\}$ and $L_n=\Lcal_{c_n,a}(F_n;Q)$. For every fixed $r>0$ and $a\ge0$, the limit \eqref{eq:mu} exists and is finite and positive, and
\begin{equation}\label{eq:main}
\frac{L_n}{\sqrt{An}}\longrightarrow\varphi_\kappa(\gamma):=\mu(\sqrt\gamma,\kappa\sqrt\gamma)
\qquad\text{in expectation and almost surely.}
\end{equation}
\end{theorem}

Theorem~\ref{thm:main} shows that, once normalized by $\sqrt{An}$, the optimal covering-route cost converges to a universal function $\varphi_\kappa(\gamma)$ of the coverage intensity $\gamma$ alone, without assuming that the chosen stops behave like an independent sample. The proof in Appendix~\ref{app:main} builds a single-route corridor boundary functional, establishes thermodynamic window limits, couples fixed- and variable-radius Poisson samples, and applies fourth-moment martingale concentration.

\begin{remark}[Stop counts]\label{rem:stopcount}
For each sample define $f_n(\kappa)=(An)^{-1/2}\Lcal_{c_n,\kappa c_n}(F_n;Q)$, with $r_n=c_n\sqrt{n/A}\to\sqrt\gamma$. Since the objective is a minimum of affine functions of $\kappa$, $f_n$ is concave; hence $\varphi_\kappa(\gamma)$ is concave and has a right derivative at zero. That derivative is at most $\sqrt\gamma$, because a minimum-cardinality zero-price solution has at most $n$ stops.

At a differentiability point $\kappa>0$, an optimal stop set $S_n^*$ satisfies, for $0<\varepsilon<\kappa$,
\[
\frac{f_n(\kappa+\varepsilon)-f_n(\kappa)}{\varepsilon}
\le\frac{r_n|S_n^*|}{n}
\le\frac{f_n(\kappa)-f_n(\kappa-\varepsilon)}{\varepsilon}.
\]
Fix $\varepsilon$, take the sample limit, and then let $\varepsilon\downarrow0$. This gives
\[
|S_n^*|/n\longrightarrow\nu_\kappa(\gamma):=\gamma^{-1/2}\partial_\kappa\varphi_\kappa(\gamma)
\]
almost surely and, since $0\le|S_n^*|/n\le1$, in $L^1$.

At $\kappa=0$, let $S_n^{*0}$ minimize stop count among zero-price cost minimizers. Using the same feasible solution at price $\varepsilon>0$ gives
\[
0\le f_n(\varepsilon)-f_n(0)\le\varepsilon\,r_n|S_n^{*0}|/n.
\]
Taking the sample limit first and then $\varepsilon\downarrow0$ yields the one-sided lower bound
\begin{equation}\label{eq:zero-stop-count}
\liminf_{n\to\infty}\frac{|S_n^{*0}|}{n}
\ge \frac{\partial_{\kappa,+}\varphi_0(\gamma)}{\sqrt\gamma}
\end{equation}
almost surely, and in expectation after integrating; equality at $\kappa=0$ does not follow automatically from subdifferential convexity.

A demand with no other demand within $2c_n$ needs its own stop. In expectation,
\[
\liminf_n\E|S_n^*|/n\ge e^{-8\gamma},\qquad |S_n^*|/n\le1.
\]
Thus the mean private-stop fraction approaches one as $\gamma\downarrow0$; an almost-sure counterpart would require a separate law of large numbers for isolated demands. In the dense regime,
\[
\liminf_{\gamma\to\infty}\gamma\liminf_{n\to\infty}|S_n^*|/n\ge\frac12,
\qquad \limsup_{\gamma\to\infty}\gamma\limsup_{n\to\infty}|S_n^*|/n\le\frac{G(\kappa)}{\kappa}\quad(\kappa>0),
\]
along the nested limits.
\end{remark}

\subsection{Sparse demand: recovering BHH}
When $\gamma\to0$, most demands lie farther apart than $2c$ and cannot share stops. Let $\beta_1$ denote the rectilinear BHH constant.
\begin{proposition}[Sparse regime]\label{prop:sparse}
As $\gamma\to0$,
\begin{equation}\label{eq:sparse}
\beta_1+(\kappa-2)\sqrt\gamma+O(\gamma^{3/2})
\le\varphi_\kappa(\gamma)\le\beta_1+\kappa\sqrt\gamma .
\end{equation}
Thus $\varphi_\kappa(0^+)=\beta_1$. For $\kappa>2$ the deviation is $\Theta(\sqrt\gamma)$, so cost initially rises above the TSP value and $\varphi_\kappa$ is non-monotone. For $\kappa\le2$, the displayed bounds give only $O(\sqrt\gamma)$.
\end{proposition}
The upper bound places a stop at every demand. The lower bound combines a demand tour formed by detouring through covering stops with the private stops forced by demands isolated beyond distance $2c$.

\subsection{Dense demand: the exact covering-path constant}
When $\gamma\to\infty$, many demands fall inside each radius-$c$ ball, so the route must sweep the whole region at spatial scale $c$. For $p\ge0$, define
\begin{equation}\label{eq:gkappa}
g(p)=\inf_{0<\eta<2}\left[\frac1\eta+\frac{p}{\eta(2-\eta)}\right]
=\frac{1+p+\sqrt{p(p+2)}}2,
\qquad
G(\kappa):=g(\kappa/2)=\frac{2+\kappa+\sqrt{\kappa(\kappa+4)}}4.
\end{equation}
For $p>0$ the minimizer is $\eta^*(p)=p+2-\sqrt{p(p+2)}$; for $p=0$ it is approached as $\eta\to2^-$. In particular $G(0)=1/2$ and $G(1)=(3+\sqrt5)/4\approx1.309017$.
\begin{proposition}[Exact dense regime]\label{prop:dense}
For every $\kappa\ge0$,
\begin{equation}\label{eq:dense}
\sqrt\gamma\,\varphi_\kappa(\gamma)\longrightarrow G(\kappa)\qquad(\gamma\to\infty).
\end{equation}
At $\kappa=0$, taking $n\to\infty$ at fixed $\gamma$ and then $\gamma\to\infty$ gives the lawnmower length $(1+o(1))A/(2c)$ almost surely; this nested limit does not cover arbitrary joint sequences.
\end{proposition}
Staggered up-and-down traversals give the upper bound, and an incremental-covered-area argument gives the matching lower bound. These constructions and the trade-off come from \citet[Theorem~1, Definition~3, Propositions~4--5]{ZengChopraSmilowitz19}. Unstaggered parallel rows remain feasible but yield only the larger constant $g(\kappa)$ for $\kappa>0$. Finite heuristic values above $G(\kappa)$ are consistent with the limit, whose $o(1)$ convergence rate is unquantified.

\begin{remark}[Canonical price of stop minimization]\label{rem:lexmin}
Covering area $A$ with radius-$c$ $\ell_1$ balls needs at least $(1-o(1))A/(2c^2)$ stops. On the canonical diamond-lattice minimum-stop cover, every closed tour through the $k$ centers has length at least $2ck=(1+o(1))A/c$, and a shortest serpentine tour attains that coefficient. The zero-stop-cost joint optimum instead reaches $(1+o(1))A/(2c)$ with more stops. Thus, on canonical minimum-stop covers, minimizing stops doubles the shortest-tour length. These configurations are also in \citet[Corollaries~1--2]{ZengChopraSmilowitz19}. The claim is not extended to arbitrary near-minimum covers.
\end{remark}

\begin{remark}[Other planar norms and road networks]\label{rem:euclidean}
For another planar norm, replace $\beta_1$ by that norm's BHH constant and adjust the row and ball-area constants. For $\ell_2$, a row of width $w$ covered by radius-$r$ Euclidean disks allows stop spacing $2\sqrt{r^2-w^2/4}$. An empirical circuity factor on a road network is an engineering approximation, not an exact network law.
\end{remark}

\section{Numerical experiments}\label{sec:numerics}
We run four finite-size checks on one stated feasible heuristic: scaling collapse, decreasing variability, agreement with the sparse construction, and agreement with the dense reference. These checks concern the heuristic and the tested grid, not exact optima or a second-order theorem.
\subsection{Setup}\label{sec:setup}
On the unit square, we place $n$ independent uniform demands, set $c=\sqrt{\gamma/n}$ and $a=\kappa c$, and evaluate \eqref{eq:functional} with the best of three feasible families: a demand-site cover followed by a 2-opt tour (with an own-stop early return when the mean coverage ball has fewer than $1.5$ points), a serpentine sweep family, and a stop at every demand. All tours use $\dd$. The heuristic's own TSP constant is $\hat\beta_1=0.996$. We report $378$ instances over $\gamma\in[0.0125,25.6]$, $\kappa\in\{0.25,1,4\}$, and $n\in\{125,\dots,8000\}$.\footnote{The heuristic gives a feasible upper estimate of each finite instance. It is not a certified bound on the thermodynamic constant or on finite-$n$ asymptotic envelopes. The demand-site restriction and early return delay consolidation near the sparse end; for $\kappa>2$, Proposition~\ref{prop:sparse} independently guarantees a hump.}
\subsection{Results}

\begin{figure}[!htbp]
\centering
\includegraphics[width=0.58\textwidth]{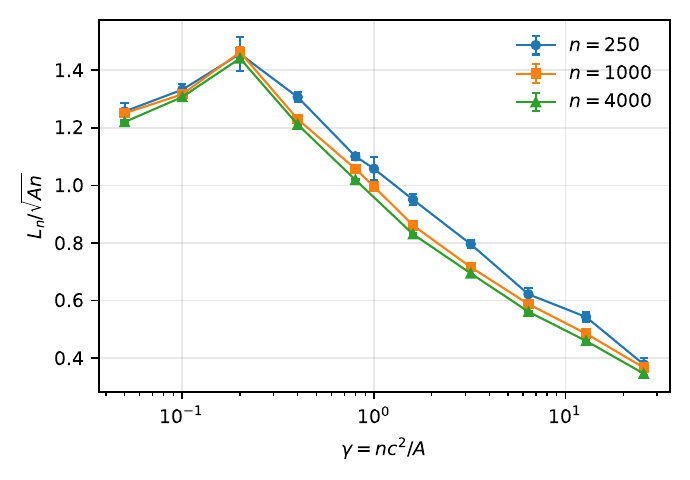}
\caption{Scaling collapse ($\kappa=1$): $L_n/\sqrt{An}$ versus $\gamma=nc^2/A$ for three instance sizes. Error bars: $\pm1$ s.d.\ across replications.}
\label{fig:collapse}
\end{figure}

\paragraph{(P1) Scaling collapse.}
Figure~\ref{fig:collapse} plots $\hat\varphi_1(\gamma)$ for three instance sizes. The curves nearly coincide: the relative spread is $2$--$3\%$ at the sparse end and at most $17\%$ in the crossover, where it reflects finite-size drift rather than scatter. Table~\ref{tab:collapse} also reports the heuristic stop fraction $\hat\nu$, which falls from $1$ to $0.04$ as $\gamma$ grows.

\begin{table}[!htbp]
\centering\small
\caption{Mean $\hat\varphi_1(\gamma)$ by instance size, and stop fraction $\hat\nu$ at $n=4{,}000$ ($\kappa=1$).}
\label{tab:collapse}
\begin{tabular}{lcccccccccc}
\toprule
$\gamma$ & 0.05 & 0.1 & 0.2 & 0.4 & 0.8 & 1.6 & 3.2 & 6.4 & 12.8 & 25.6\\
\midrule
$n=250$   & 1.256 & 1.332 & 1.456 & 1.306 & 1.101 & 0.950 & 0.796 & 0.622 & 0.543 & 0.379\\
$n=1{,}000$ & 1.250 & 1.316 & 1.462 & 1.230 & 1.057 & 0.861 & 0.716 & 0.588 & 0.486 & 0.368\\
$n=4{,}000$ & 1.220 & 1.307 & 1.441 & 1.211 & 1.019 & 0.831 & 0.695 & 0.562 & 0.460 & 0.347\\
\midrule
$\hat\nu$ ($n{=}4{,}000$) & 1.00 & 1.00 & 1.00 & 0.59 & 0.44 & 0.31 & 0.20 & 0.12 & 0.07 & 0.04\\
\bottomrule
\end{tabular}
\end{table}

\begin{figure}[!htbp]
\centering
\includegraphics[width=0.95\textwidth]{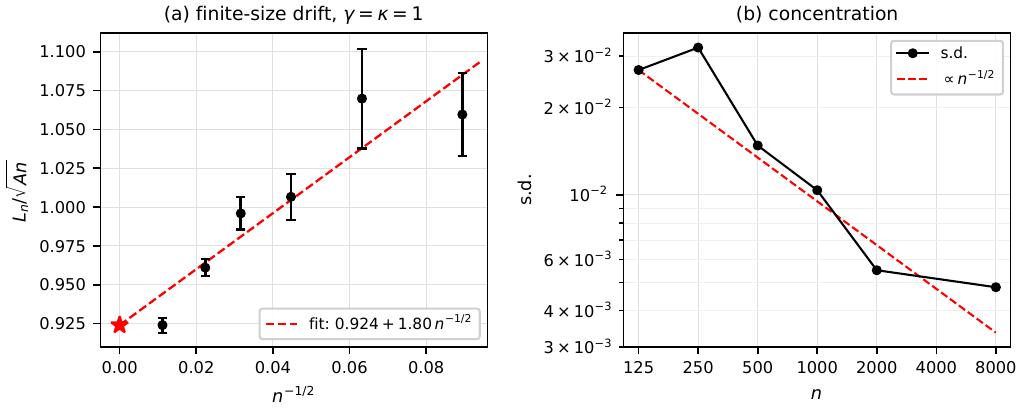}
\caption{Convergence at $\gamma=\kappa=1$. (a) Mean of $L_n/\sqrt{An}$ versus $n^{-1/2}$ with linear fit; the star marks the extrapolated limit. (b) Standard deviation versus $n$ (log--log) against the $n^{-1/2}$ reference.}
\label{fig:convergence}
\end{figure}

\paragraph{(P2) Empirical standard deviations.}
At $\gamma=\kappa=1$, Figure~\ref{fig:convergence}(a) shows the heuristic mean drifting linearly in $n^{-1/2}$, with extrapolated limit about $0.92$. Panel (b) shows the standard deviation falling from $0.027$ to $0.005$, roughly like $n^{-1/2}$ on this grid. This is an empirical pattern, not a proved second-order rate.

\begin{figure}[!htbp]
\centering
\includegraphics[width=0.58\textwidth]{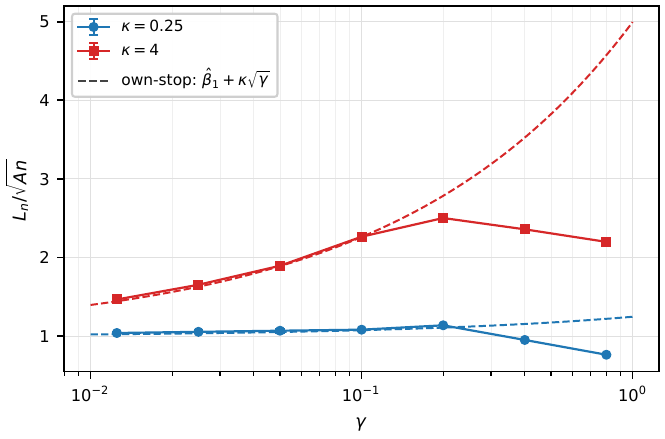}
\caption{Sparse regime: $\hat\varphi_\kappa(\gamma)$ for $\kappa\in\{0.25,4\}$ at $n=1{,}000$, with own-stop predictions $\hat\beta_1+\kappa\sqrt\gamma$ (dashed).}
\label{fig:kappa}
\end{figure}

\paragraph{(P3) Sparse regime and the role of $\kappa$.}
Figure~\ref{fig:kappa} compares $\hat\varphi_\kappa$ with the own-stop prediction $\hat\beta_1+\kappa\sqrt\gamma$. At $\gamma=0.0125$ and $\kappa=4$, the prediction is $1.443$ and the measured mean is $1.466$ ($1.6\%$). For $\kappa=4>2$, cost rises from $1.466$ to $2.502$, a factor of $1.707$, before consolidation reverses it, consistent with Proposition~\ref{prop:sparse}.

\begin{figure}[!htbp]
\centering
\includegraphics[width=0.95\textwidth]{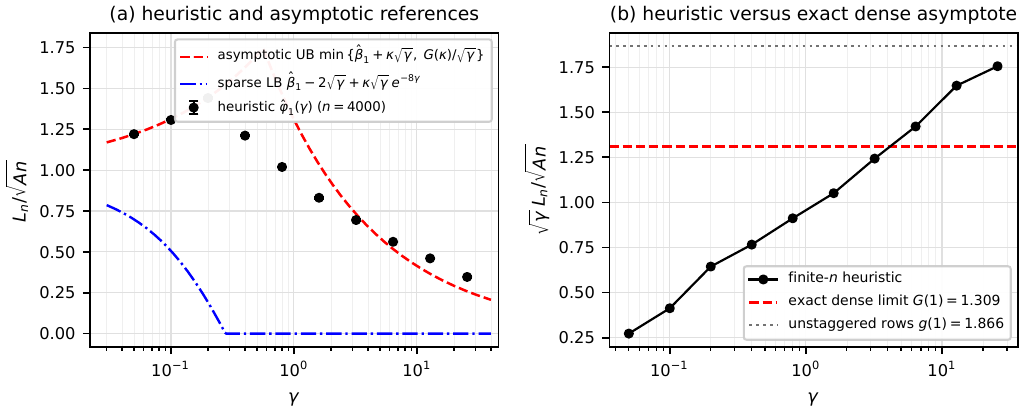}
\caption{Dense regime ($\kappa=1$, $n=4{,}000$). (a) Finite-$n$ heuristic values with sparse and asymptotic upper reference curves, not a finite-$n$ certified sandwich. (b) Scaled finite heuristic values, the exact dense constant $G(1)=1.309$, and the suboptimal unstaggered-row upper constant $g(1)=1.866$.}
\label{fig:bounds}
\end{figure}

\paragraph{(P4) Dense regime.}
Figure~\ref{fig:bounds} compares the finite heuristic against asymptotic reference curves, including the exact dense envelope $G(1)/\sqrt\gamma$. Panel~(b) plots $\sqrt\gamma\,\hat\varphi_1$: at $\gamma=3.2$, $6.4$, $12.8$, and $25.6$, the heuristic yields $1.24$, $1.42$, $1.65$, and $1.76$, lying between the exact dense limit $G(1)=1.309$ and the unstaggered-row constant $g(1)=1.866$. Because the heuristic uses an unstaggered sweep rather than the staggered construction attaining $G(1)$, and because finite-$\gamma$ drift is unquantified, these finite-grid values stay well above $G(1)$.

\subsection{Summary of empirical findings}
The heuristic shows approximate scaling collapse, decreasing variability, and consistency with the sparse and dense references on the tested grid. Because several design points have only three replications, fitted slopes and extrapolations are exploratory rather than rate validation.

\section{Non-uniform demand}\label{sec:nonuniform}

Real service districts rarely have uniform demand. In the classical BHH law, a density $\delta$ enters linearly in $\sqrt{\delta}$ via $\int\sqrt{\delta(x)}\,dx$. For covering routes, however, local stop consolidation depends on local demand density, so $\varphi_\kappa$ enters the integral evaluated at the local intensity $\gamma_0\delta(x)$.

\begin{theorem}[Non-uniform demand]\label{thm:nonuniform}
Let $\delta$ be an almost-everywhere continuous probability density on a compact region $R$ with boundary of measure zero and $0<\delta_{\min}\le\delta(x)\le\delta_{\max}<\infty$ on $R$. Let $X_1,\dots,X_n$ be independent with density $\delta$, let $c_n\to0$ with $nc_n^2\to\gamma_0\in(0,\infty)$, and let $a=\kappa c_n$. Write $F_n=\{X_1,\dots,X_n\}$ and $L_n=\Lcal_{c_n,a}(F_n;Q)$ for a bounding square $Q\supset R$. Then
\begin{equation}\label{eq:nonuniform}
\frac{L_n}{\sqrt n}\longrightarrow\int_R \sqrt{\delta(x)}\,\varphi_\kappa(\gamma_0\delta(x))\,dx
\qquad\text{in expectation and in probability.}
\end{equation}
The almost-sure mode for the nested binomial sample is not claimed; the localization argument does not prove it.
\end{theorem}

Appendix~\ref{app:nonuniform} tiles the region into nearly uniform cells, sandwiches each good cell between lower and upper densities, and controls exceptional cells. The result is an integral of the local uniform law.

\subsection{Out-of-sample validation}

We test whether a curve calibrated only on uniform instances predicts two non-uniform families at $n=4000$ and $\kappa=1$: constant blocks ($\delta=1.6$ on the left half, $0.4$ on the right) and a ramp $\delta(x)=\tfrac23(1+x_1)$, for $\gamma_0\in\{0.5,1,2,4,8\}$. Predictions use only the uniform-calibrated curve. Across the ten cases, the maximum observed relative error is $2.73\%$. Both prediction and measurement use the same heuristic and finite $n$, so this is transfer evidence for these families, not exact-optimum validation.

\begin{figure}[!htbp]
\centering
\includegraphics[width=0.95\textwidth]{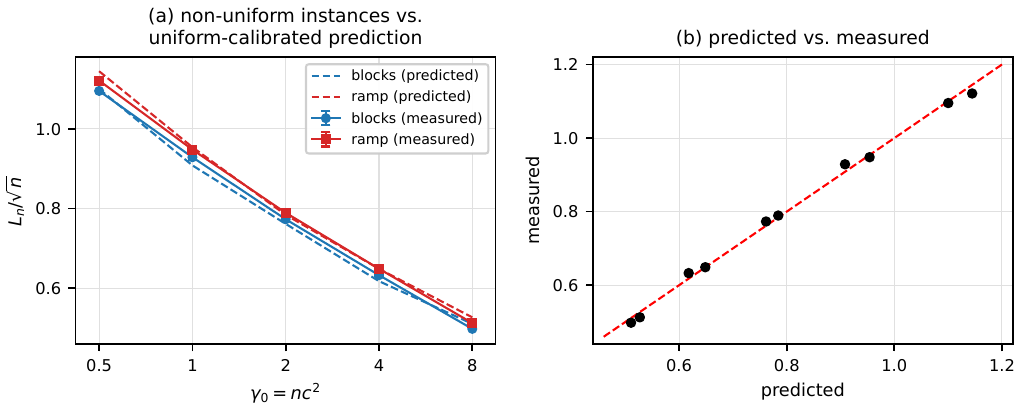}
\caption{Heuristic transfer across two non-uniform families ($\kappa=1$, $n=4{,}000$): measured costs versus predictions from the uniform-calibrated curve alone. Maximum relative error $2.7\%$.}
\label{fig:nonuniform}
\end{figure}

\section{A two-term model for practical route sizes}\label{sec:twoterm}

Theorem~\ref{thm:main} is a first-order law. Practical routes have only a few dozen demands, and Figure~\ref{fig:convergence}(a) shows a visible finite-size drift. We therefore calibrate the empirical two-term model
\begin{equation}\label{eq:twoterm}
\frac{L_n}{\sqrt{An}}\approx\varphi_\kappa(\gamma)+\frac{b_\kappa(\gamma)}{\sqrt n}.
\end{equation}
For each $\gamma$, we fit $(\hat\varphi_\infty,\hat b)$ by least squares over the listed sizes. Table~\ref{tab:twoterm} reports the $\kappa=1$ fit. The coefficient $\hat b$ is largest in the consolidation crossover $\gamma\approx0.4$--$3$. At $\gamma=1$, the six sizes used in the fit agree with the predictions within about $3\%$; this is an in-sample residual, not a held-out accuracy claim.

\begin{table}[!htbp]
\centering\small
\caption{Two-term fit \eqref{eq:twoterm} for $\kappa=1$: limit estimate $\hat\varphi_\infty$ and finite-size coefficient $\hat b$.}
\label{tab:twoterm}
\begin{tabular}{lccccccccccc}
\toprule
$\gamma$ & 0.05 & 0.1 & 0.2 & 0.4 & 0.8 & 1.0 & 1.6 & 3.2 & 6.4 & 12.8 & 25.6\\
\midrule
$\hat\varphi_\infty$ & 1.22 & 1.30 & 1.44 & 1.17 & 1.00 & 0.92 & 0.79 & 0.66 & 0.54 & 0.43 & 0.34\\
$\hat b$             & 0.69 & 0.53 & 0.25 & 2.07 & 1.67 & 1.80 & 2.57 & 2.19 & 1.25 & 1.76 & 0.63\\
\bottomrule
\end{tabular}
\end{table}

We emphasize the division of labor: $\varphi_\kappa$ is the theoretical limit, while $\hat\varphi_\infty$ and $\hat b$ are fitted heuristic coefficients. A rigorous common $n^{-1/2}$ second-order theorem remains open. The fit supports interpolation on the tested grid, not a global accuracy guarantee.

\section{Case study: duration-constrained fleet sizing}\label{sec:casestudy}

We now assemble the toolkit---$\varphi_\kappa$, the non-uniform composition \eqref{eq:nonuniform}, and the two-term correction \eqref{eq:twoterm}---into the strategic planning question that motivates this line of work: \emph{how many buses does a school need when student locations are known only as a density?}

\subsection{Setting}

A $6\times6$-mile district contains a school at its center, and students within a $1$-mile rectilinear walk zone are excluded from busing. The demand density (students per square mile) consists of a uniform base of $6$ plus two Gaussian residential clusters with expected loads of $350$ and $300$ students (standard deviations $0.9$ and $0.8$ miles), giving $783$ expected bused students. Operating parameters follow transit practice: walking radius $c=0.25$ miles, dwell time $45$ seconds per stop (distance equivalent $a=0.25$ miles at $20$ mph, so $\kappa=a/c=1$), bus speed $20$ mph, boarding time $6$ seconds per student, and maximum route duration $d_{\max}=45$ minutes including the return leg. Each bus serves one zone, so fleet size equals zone count, and rectilinear distance models a grid street network.

\subsection{CA estimate and operational simulation}

\emph{CA estimate.} A zone at location $x$ has local student density $\rho(x)$, local intensity $\gamma(x)=c^2\rho(x)$ (independent of zone size), and line-haul distance $\ell(x)$ to the school. With $n$ students, zone area $n/\rho(x)$, speed $v$, and boarding rate $\tau_b$, the round-trip duration estimate is
\begin{equation}\label{eq:duration}
D(n,x)\;=\;\frac{2\ell(x)}{v}\;+\;\frac{n}{v\sqrt{\rho(x)}}\,
\varphi^{\mathrm{eff}}_\kappa\!\bigl(\gamma(x),n\bigr)\;+\;\tau_b\,n,
\qquad
\varphi^{\mathrm{eff}}_\kappa(\gamma,n)=\hat\varphi_\infty(\gamma)+\frac{\hat b(\gamma)}{\sqrt n},
\end{equation}
where the middle term converts the covering-route cost (including stop dwell via $\kappa$) to travel time. Setting $D(n^*,x)=d_{\max}$ and solving yields the maximal zone load $n^*(x)$ via a rapid fixed-point iteration, and integrating $\rho(x)/n^*(x)$ gives the fleet estimate
\begin{equation}\label{eq:fleet}
V_{\mathrm{CA}}\;=\;\int_R\frac{\rho(x)}{n^*(x)}\,dx .
\end{equation}
We evaluate \eqref{eq:fleet} in three variants: \emph{naive} ($\hat\varphi_\infty$ only), \emph{two-term} (as written), and \emph{two-term + chord}. The chord variant credits a zone route for entering and leaving via the line-haul: opening a closed $k$-stop tour removes one inter-stop edge without removing any stop. Discounting only the travel component with $\varphi_{\mathrm{stop}}=\kappa\sqrt{\gamma}\,\hat\nu(\gamma)$ and $k=\max\{\hat\nu(\gamma)n,2\}$ yields
\begin{equation}
\varphi_{\mathrm{chord}}=(1-1/k)\bigl(\varphi_\kappa^{\mathrm{eff}}-\varphi_{\mathrm{stop}}\bigr)+\varphi_{\mathrm{stop}}.
\end{equation}
This variant provides an \emph{ideal-partition} benchmark.

\emph{Simulation.} Across $\SyntheticReplications$ replications, we draw Poisson student counts (mean $783$) and partition the region into rectilinear rings swept by angle, following classical ring-radial CA zoning \citep{Newell86}. Each zone grows student by student and is routed with a greedy stop cover plus a 2-opt tour anchored at the school. Every seed and candidate addition is checked against the $45$-minute cap; oversized seeds split, and any over-cap singleton is flagged infeasible. All $\SyntheticRouteCount$ simulated routes are feasible, with maximum duration $\SyntheticMaxDur$ minutes and average duration $\SyntheticMeanDur$ minutes ($\SyntheticUtilization\%$ of the cap). A companion CSV logs every route's load, duration, and slack.

\subsection{Results}

\begin{figure}[!htbp]
\centering
\includegraphics[width=0.97\textwidth]{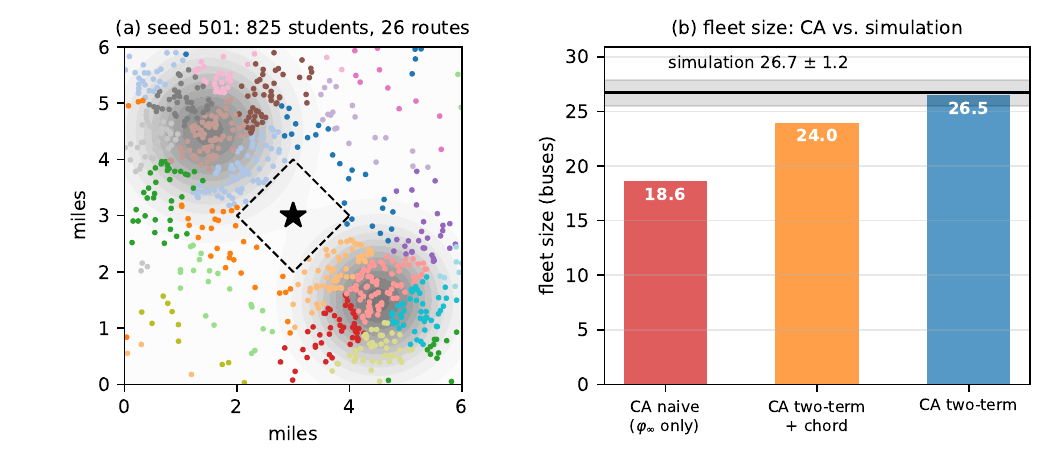}
\caption{Fleet-sizing case study. (a) One replication: student sample (colored by route), density contours (gray), walk-zone diamond, and school ($\star$). (b) Fleet size: three CA variants versus operational simulation (horizontal line: mean of eight replications normalized to expected enrollment; band: $\pm1$ s.d.).}
\label{fig:casestudy}
\end{figure}

Figure~\ref{fig:casestudy} compares the three CA formulas with the simulation, normalizing each replication's fleet by realized-to-expected enrollment. Normalized simulation requires $\SyntheticFleetMean\pm\SyntheticFleetSD$ buses ($\SyntheticRawFleetMean\pm\SyntheticRawFleetSD$ unnormalized). The naive CA estimate ($\SyntheticCANaive$ buses) undersizes the fleet by $\SyntheticNaiveUnder\%$, showing that an asymptotic curve applied directly to finite routes creates substantial underprovisioning risk. Adding the finite-size correction raises the CA estimate to $\SyntheticCATwo$ buses, matching the normalized simulation mean within $\SyntheticTwoDiff\%$. The chord-corrected benchmark ($\SyntheticCAChord$ buses) lies $\SyntheticChordBelow\%$ below the simulation mean; this spread reflects combined ideal-partition, discrete-zoning, heuristic-routing, and finite-load implementation gaps, consistent with classical CA partitioning losses \citep{Daganzo05}.

Beyond the headline numbers, the case study illustrates the intended division of labor in practice: the universal curve is estimated once (Section~\ref{sec:numerics}); the district's geography enters only through $\rho$, $\ell$, and the walk zone; and the planner obtains both a realistic estimate (two-term) and an aspirational benchmark (chord-corrected) whose gap quantifies what better zoning could recover.

\subsection{Limitations and deployment requirements}\label{sec:limitations}
The experiments compare one duration-constrained heuristic with three continuous approximations; they are not an integer fleet optimization or an operational ground-truth comparison. A positive CA load $n^*(x)$ is meaningful only when $2\ell(x)/v<d_{\max}$ and the chosen minimum operational load is feasible. Locations failing that condition must be recorded as infeasible, not protected by an artificial load floor. Vehicle capacity also imposes $n^*(x)\le C_{\mathrm{veh}}$ when applicable. The chord variant is an ideal-partition approximation, not a consequence of Theorem~\ref{thm:main}.

Full deployment requires validation of the demand allocation, network metric, stop-location heuristic, route durations, and observed fleet counts. To support independent verification, our companion outputs record every simulated route's load, duration, and slack.

\section{Directed road-network case study: Sha Tin}\label{sec:hkcase}

\textbf{Evidence status.} This section illustrates the planning workflow on a directed OpenStreetMap (OSM) street graph of Sha Tin, Hong Kong, under a synthetic residential-floor-area demand model. Because no observed school-bus route counts or schedules were available for the two modeled schools, CA estimates and simulated routes are compared against each other rather than against operational fleet data.

\subsection{Network and demand setup}
Street topology comes from an OSM snapshot timestamped 2026-11-26T11:55:14Z; building extract timestamps are recorded in the provenance metadata. The largest strongly connected component of the directed road graph has $5{,}938$ nodes and $9{,}619$ directed edges. Outbound and return legs are tracked separately in CA travel times, and 2-opt evaluates sequence reversals using exact directed arc costs rather than symmetrized shortest paths. OSM data are used under ODbL (\url{https://www.openstreetmap.org/copyright}).

Residential demand weights use $7{,}085$ residential-tagged buildings; when building height is missing, levels are imputed from the median of explicitly tagged buildings ($7{,}505$ buildings in the broader extraction). Coordinates use the analytical WGS84/UTM zone 50N projection, and the study area uses a rectangular bounding box because the matched OSM boundary relation lacked outer-way polygon geometry. This bounding-box filter is a stated approximation relative to administrative polygon boundaries.

We model two schools by exact OSM name match: Leung Kui Kau Lutheran Primary School (roll $810$) and Jockey Club Ti-I College (roll $990$). Base student demand equals $0.1263$ times the school roll, allocated proportionally to residential floor area, and students within a one-mile network walk distance are excluded without renormalizing the remaining bused load. Expected bused students, integer-sampled load, and walk-omitted students are logged separately per replication. Every route satisfies the complete directed school--stop--school $45$-minute duration cap: initial oversized seeds are split, any over-cap singleton renders a replication infeasible, and positive CA loads are never floored artificially.

\subsection{Model comparison results}
\begin{figure}[!htbp]
\centering
\includegraphics[width=0.92\textwidth,trim=0 16pt 0 24pt,clip]{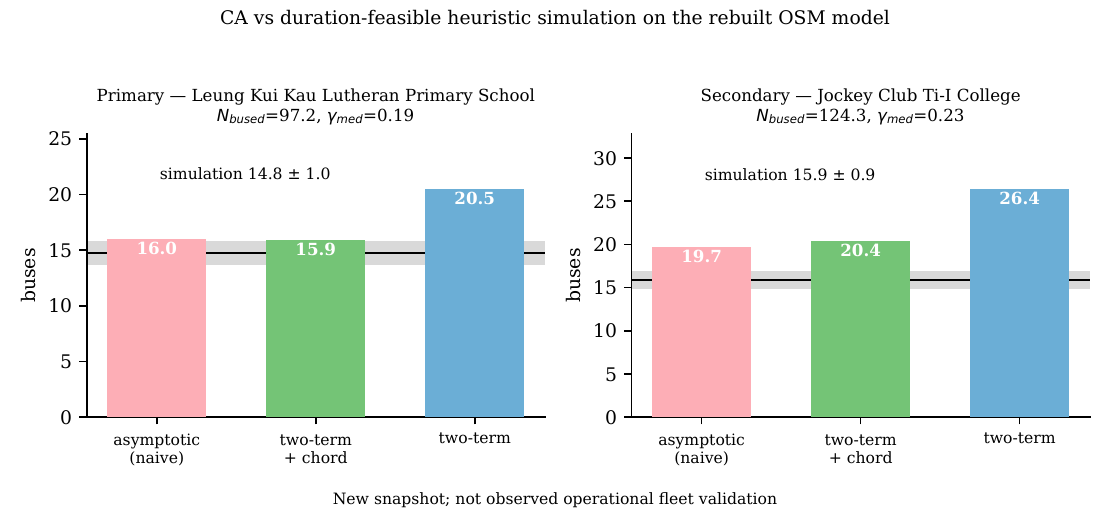}
\caption{CA variants versus the duration-feasible heuristic fleet on the directed OSM model (eight replications per school; horizontal line marks the mean and shaded band shows $\pm1$ SD).}
\label{fig:hkfleet}
\end{figure}

Table~\ref{tab:hkresults} and Figure~\ref{fig:hkfleet} summarize the $16$ Monte Carlo replications (seeds $1000$--$1007$ per school). Demand-weighted intensity quantiles follow the modeled bused load, and the descriptive circuity multiplier between network and rectilinear distances is $\HKRho$ (computed from seeded node-pair comparisons); this multiplier is treated purely as a site descriptor rather than a universal network law.

\begin{table}[!htbp]
\centering\small
\caption{Directed OSM model outputs for Sha Tin. ``Simulation'' denotes the duration-feasible routing heuristic under the synthetic floor-area demand model rather than observed operations; SD is computed over eight replications.}
\label{tab:hkresults}
\begin{tabular}{@{}lrrrrrrr@{}}
\toprule
School (level) & Roll & Bused & $\gamma_{\mathrm{med}}$ & Naive & Two+chord & Two-term & Simulation \\
\midrule
Leung Kui Kau (primary) & $810$ & $97.2$ & $0.19$ & $16.0$ & $15.9$ & $20.5$ & $14.8\pm1.0$\\
Jockey Club Ti-I (secondary) & $990$ & $124.3$ & $0.23$ & $19.7$ & $20.4$ & $26.4$ & $15.9\pm0.9$\\
\bottomrule
\end{tabular}
\end{table}

\begin{figure}[!htbp]
\centering
\includegraphics[width=0.72\textwidth,trim=0 0 0 33pt,clip]{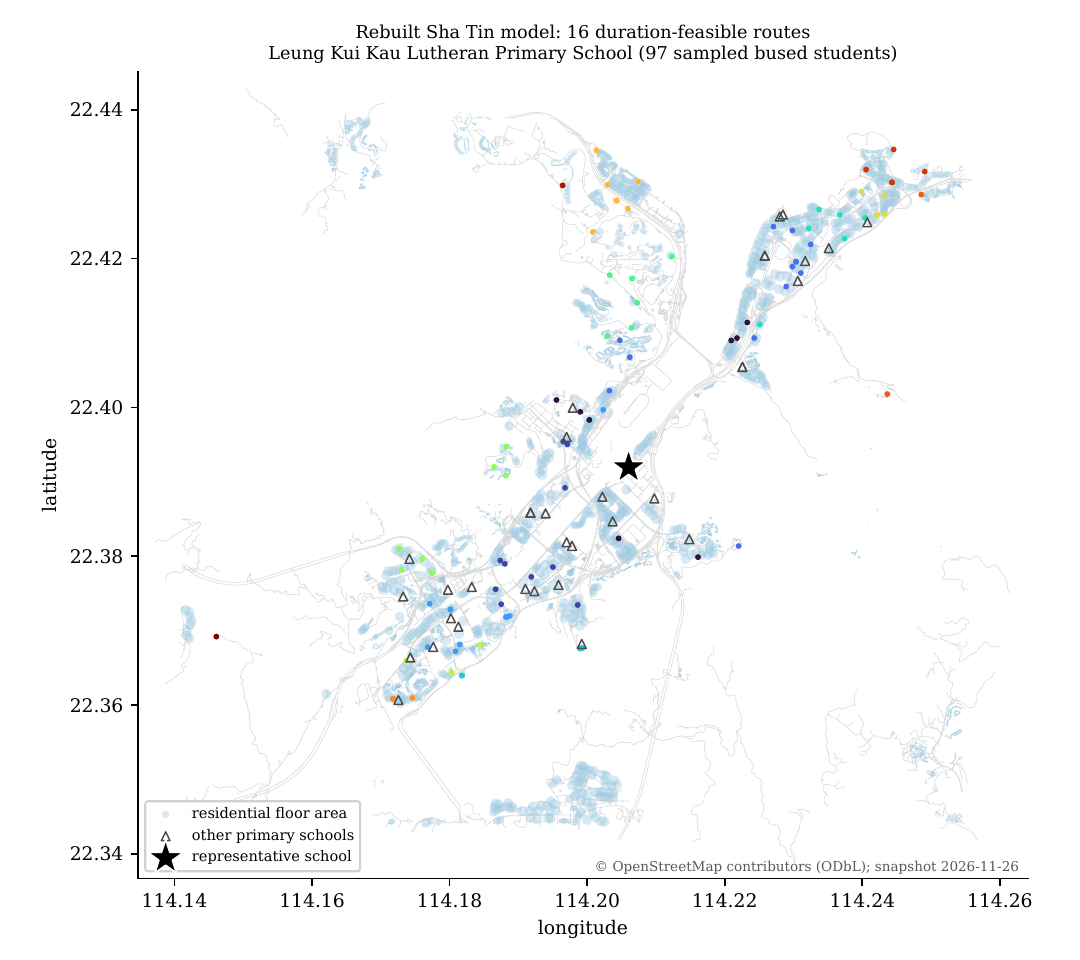}
\caption{Directed OSM model for the first primary replication (Leung Kui Kau Lutheran Primary School: $97$ sampled bused students, $16$ duration-feasible routes): residential floor area, directed street graph, school locations, and simulated fleet (OpenStreetMap contributors, ODbL; synthetic demand allocation).}
\label{fig:hkmap}
\end{figure}

The demand-weighted 10th--90th intensity ranges are $\HKPGammaPten$--$\HKPGammaPninety$ for the primary scenario and $\HKSGammaPten$--$\HKSGammaPninety$ for the secondary scenario. Figure~\ref{fig:hkmap} displays the first primary simulated fleet. Across all $245$ simulated routes, the maximum complete-route duration is $44.9354$ minutes and minimum slack is $0.0646$ minutes, confirming that every route respects the $45$-minute cap.

\begin{figure}[!htbp]
\centering
\includegraphics[width=0.58\textwidth]{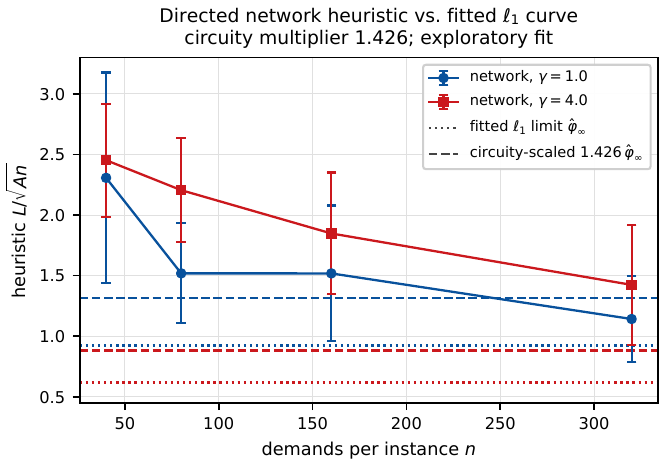}
\caption{Exploratory directed-network covering-route heuristic versus the fitted $\ell_1$ limit and its circuity-scaled curve. This comparison does not establish an exact network asymptotic or a universal circuity multiplier.}
\label{fig:hkvalidation}
\end{figure}

\subsection{Interpretation and limitations}
The three CA variants compare continuous planning approximations under a single shared network and demand model; fleet differences alone cannot diagnose real service shortages or establish universal transfer of planar curves to street graphs. Numerical values remain sensitive to the modeled bus share, catchment assignment, floor-area weights and imputed heights, nearest-node snapping, fixed $20$ mph speed, and ring-radial zoning heuristic. Above all, validating the workflow against practice will require observed route schedules and empirical fleet counts. Companion archives retain the road graph, query checksums, directed distance matrix, route-level duration logs, and figure scripts for full reproducibility.

\section{Implications for planning practice}\label{sec:implications}
\paragraph{Using the curve responsibly.}
The scaling law separates exogenous demand count from optimized stop count, supporting the local route-length form $\sqrt{An}\,\varphi_\kappa(nc^2/A)$ when fitted curves and stop fractions come from a consistent routing method. At practical route sizes, planners must account separately for finite-sample drift, road-network circuity, demand uncertainty, and heuristic optimality gaps; a first-order asymptotic formula does not certify route feasibility.

\paragraph{Objective design.}
Minimizing stop count and minimizing total route cost lead to different designs. The canonical dense example shows that choosing stops solely to minimize $|\!S\!|$ can double travel length, even though no universal factor-two bound holds for arbitrary near-minimal covers. Where stop counts are used in planning, the minimum-cardinality tie-break at $a=0$ and differentiability requirements for the stop-count law must be observed.

\paragraph{Evidence levels.}
Route-level CSV logs confirm duration feasibility in the synthetic benchmark, whereas the Sha Tin network model awaits empirical validation. Keeping this boundary explicit separates verified theoretical asymptotics and reproducible simulation benchmarks from operational field evidence.

\section{Conclusion}\label{sec:conclusion}
By formulating covering-route cost directly on independent demand points, we obtain a BHH-type square-root law without assuming independent stops. Coordinate scaling isolates the dimensionless intensity $\gamma=nc^2/A$, leading to a universal limit $\varphi_\kappa(\gamma)$ proved in expectation and almost surely; the sparse limit recovers BHH, the dense limit hits the exact covering-path constant $G(\kappa)=g(\kappa/2)$, and spatial localization integrates $\varphi_\kappa$ across regular non-uniform densities in expectation and in probability.

In computational studies using a feasible routing heuristic, uniform-calibrated curves predict non-uniform densities within $2.7\%$ error, and an empirical $n^{-1/2}$ correction eliminates a $30\%$ asymptotic fleet-undersizing bias down to $1\%$ in synthetic duration-constrained simulation. A directed-network case study in Sha Tin illustrates how to deploy the framework on real street topology while highlighting the need for observed operational data before field validation.

Important directions for future work include the signed sparse correction for $\kappa<2$, almost-sure convergence under non-uniform densities, rigorous $n^{-1/2}$ second-order rates, stop counts at non-differentiability points, stability of general near-minimal covers, capacitated and multi-school extensions, and empirical validation against operational bus fleets.

\appendix
\section{Proofs}\label{app:proofs}

The appendix contains the technical proofs. Readers mainly interested in the transportation interpretation can stop after Section~\ref{sec:conclusion}; every statement used there is proved or explicitly scoped below. All theoretical results in this paper (theorems, propositions, lemmas, and remarks) have also been formalized and kernel-verified in Lean~4 (v4.28.0 / Mathlib~v4.28.0) with no \texttt{sorry} or custom axioms; the source code and verification scripts are available at \url{https://github.com/wbfan1981/covering-route-lean}.

\subsection{Proof of Lemma~\ref{lem:scaling}}
Scaling every point by $\alpha$ maps feasible solutions for $(F,c,Q)$ bijectively to feasible solutions for $(\alpha F,\alpha c,\alpha Q)$. It multiplies tour length by $\alpha$ and stop cost by $\alpha$, because the rescaled stop price is $\alpha a$. Identity \eqref{eq:reduction} follows by taking $\alpha=\sqrt{n/A}$, writing $Q=q+[0,\sqrt A]^2$, and taking $\tilde X_i=\alpha(X_i-q)$, which are IID uniform on $[0,\sqrt n]^2$. \qed

\subsection{Proof of Theorem~\ref{thm:main}}\label{app:main}
The proof proceeds in four stages: (1) deterministic stability, subadditivity, and a single-route corridor boundary functional; (2) the fixed-radius thermodynamic limit via dyadic tiling and multigrid strong laws; (3) continuity in Poisson intensity and extension to variable radii; and (4) mean de-Poissonization paired with a fourth-moment martingale concentration inequality.

\subsubsection{Deterministic lemmas}

\paragraph{Attainment, insertion, and positivity.}
Throughout Appendix~\ref{app:main}, fix $r>0$ and $a\ge0$, write $Q(\lambda):=[0,\lambda)^2$ for the side-$\lambda$ square window, and abbreviate $\Lcal(F):=\Lcal_{r,a}(F;Q(\lambda))$ when the window is clear.

\begin{lemma}[Basic properties]\label{lem:basic}
The minimum defining $\Lcal$ is attained and is Borel measurable as a function of the demand. Moreover,
\begin{enumerate}
\item If $F\subseteq F'$, then $\Lcal(F)\le\Lcal(F')$.
\item There is a universal $C$ with
\begin{equation}\label{eq:insertion}
0\le \Lcal(F\cup F')-\Lcal(F)
 \le C\lambda\sqrt {|F'|}+a|F'|+C(\lambda+r)
\end{equation}
for finite $F,F'\subseteq Q(\lambda)$.
\item For $N\sim\operatorname{Poisson}(\lambda^2)$ and $\lambda\ge1$,
\begin{equation}\label{eq:ui}
\lambda^{-2}\Lcal(\Pcal\cap Q(\lambda))
 \le C\sqrt{N/\lambda^2}+aN/\lambda^2+C/\lambda.
\end{equation}
\end{enumerate}
\end{lemma}

\begin{proof}
Any tour may be shortcut to a shortest tour through its stops without increasing length. For $F\ne\varnothing$, choose one covering stop for each demand and discard every unselected stop; retain one covering stop even when other selected stops also cover that demand. Shortcutting the tour through the retained stops preserves feasibility and non-increasing cost, and leaves at most $|F|$ stops, each in the compact $r$-neighborhood of $Q(\lambda)$. (The empty instance has value zero separately.)

For each fixed $k\le|F|$, feasible stop vectors in that compact neighborhood form a closed bounded set: coverage is a finite conjunction of continuous minimum-distance inequalities. Shortest-tour length is the minimum of finitely many continuous tour orders and is therefore continuous. Minimizing over each compact fixed-$k$ set and then over the finitely many $k$ proves attainment. These finite-dimensional minima also give Borel measurability of the value. If $m_k(F)$ is that fixed-$k$ minimum, the extrema of $\{k:m_k(F)=\Lcal(F)\}$ are Borel, because they are finite extrema on equality sets of Borel functions. This supplies measurable minimum- and maximum-cardinality optimal stop-count selections, including the zero-price minimum-cardinality tie-break.

Property (1) is constraint deletion. For (2), splice an optimum for $F$ to the own-stop solution for $F'$. The deterministic planar bound $\TSP(F')\le C\lambda\sqrt{|F'|}+C\lambda$ and splicing add $O(\lambda+r)$, so the right side follows. Deletion is obtained by applying the same inequality from the smaller sample. The own-stop bound implies (3). Since $\E(N/\lambda^2)=1$ and $\E(N/\lambda^2)^2=1+\lambda^{-2}$, (3) in particular yields uniform integrability of the normalized costs.
\end{proof}

\begin{lemma}[Partition subadditivity]\label{lem:partition}
If a rectangle $Q(\lambda)$ is partitioned into semi-open rectangles $Q_i$, then
\begin{equation}\label{eq:subadd}
\Lcal(F\cap Q(\lambda))\le\sum_i\Lcal(F\cap Q_i)+C_0\sum_i\diam Q_i,
\end{equation}
with $C_0$ independent of the partition, $r$, and $a$. For an $m\times m$ square grid, the final term is $O(m\lambda)$ uniformly in $m$.
\end{lemma}
\begin{proof}
Coordinatewise projection into each closed cell is $1$-Lipschitz in $\ell_1$, fixes cell demands, preserves coverage, and cannot lengthen a cell-optimal tour. Concatenating the clamped cell solutions then uses only splicing edges in $Q(\lambda)$. Uniform geometry bounds the total added length by a universal multiple of $\sum_i\diam Q_i$. In an $m\times m$ square grid, that sum is $O(m\lambda)$.
\end{proof}

\begin{lemma}[Positive density]\label{lem:positive}
Write $\Phi_{r,a}(\lambda)=\E\Lcal_{r,a}(\Pcal\cap Q(\lambda);Q(\lambda))$. For every fixed $r>0$, there is $\theta(r)>0$ with
$\liminf_{\lambda\to\infty}\Phi_{r,a}(\lambda)/\lambda^2\ge\theta(r)$, independently of $a\ge0$.
In fact one may take $\theta(r)=(1-e^{-16r^2})/(64r)$.
\end{lemma}
\begin{proof}
Use the sublattice of side-$4r$ cells with both indices even, and choose one demand from every occupied selected cell. Occupancies are independent with probability $1-e^{-16r^2}$. The number $K$ of chosen demands has mean asymptotic to $\lambda^2(1-e^{-16r^2})/(64r^2)$. Chosen demands in distinct cells are at least $4r$ apart, so their covering stops are distinct and at least $2r$ apart. A closed tour through them has length at least $2r(K-1)_+$ (the exceptional case $K=1$ has zero tour length). Thus $\E\Lcal\ge2r\E(K-1)_+$. Since $\E(K-1)_+=\E K-\Pr(K\ge1)$ and $\Pr(K\ge1)\to1$, the claimed positive lower bound follows after absorbing boundary effects.
\end{proof}

\paragraph{A single-route corridor boundary functional.}

For a semi-open rectangle $Q$, let $\Lcal^B(F;Q)$ be the infimum of paid length plus $a|S|$ over solutions of the following form. A solution is the image of one continuous \emph{single finite polygonal route} $T$, either closed or a path with both endpoints on $\partial Q$, traveling along $\partial Q$ being free. Repeated arcs and repeated attached closed excursions are allowed, but a disconnected union of interior loops is not. Every demand $x$ with $\dd(x,\partial Q)>r$ must be covered by a stop on $T$; all other demands are exempt. The zero solution has value zero for $F=\varnothing$. Traversal multiplicities, self-intersections, and closed excursions are permitted. Near-minimizers may be used whenever convenient, absorbing arbitrarily small constants into repair errors.

Requiring one route, rather than a family of arbitrary interior paths, is essential. In particular, isolated interior zero-length paths and disconnected positive-length interior loops are not admissible. Attached closed excursions created by later restrictions are admissible.

\begin{lemma}[Boundary properties]\label{lem:boundary}
The following hold.
\begin{enumerate}
\item \textbf{Superadditivity.} If $\{Q_i\}$ partitions $Q$, then
\begin{equation}\label{eq:super}
\Lcal^B(F;Q)\ge\sum_i\Lcal^B(F\cap Q_i;Q_i).
\end{equation}
\item \textbf{Two-sided comparison.} We have $\Lcal^B\le\Lcal$, and there is $C_{r,a}$, locally continuous on compacta of $(0,\infty)\times[0,\infty)$, with
\begin{equation}\label{eq:repair}
\Lcal(F;Q(\lambda))\le\Lcal^B(F;Q(\lambda))+C_{r,a}(\lambda+r)
\end{equation}
for every $\lambda>0$.
\item \textbf{Window monotonicity.} If $Q_1\subseteq Q_2$, then
\begin{equation}\label{eq:window}
\Lcal^B(F\cap Q_1;Q_1)\le\Lcal^B(F\cap Q_2;Q_2).
\end{equation}
\end{enumerate}
\end{lemma}

\begin{proof}
\emph{Superadditivity.} A demand $x$ non-exempt in $Q_i$ is also non-exempt in $Q$: a segment to a nearest point of $\partial Q$ leaves $Q_i$ at a point of $\partial Q_i$, hence $\dd(x,\partial Q_i)\le\dd(x,\partial Q)$. Its covering stop belongs to $Q_i$, otherwise $\dd(x,\cdot)\ge\dd(x,\partial Q_i)>r$. Cut a global route at cell interfaces and assign each stop to its cell. Restricted excursions can be joined along each cell's free boundary without additional paid length. Taking near-minimizers proves (\ref{eq:super}).

\emph{Two-sided comparison.} Coordinatewise clamping into $Q(\lambda)$ is $1$-Lipschitz in $\ell_1$, fixes demands, can only decrease tour length, and preserves coverage. A projected ordinary closed tour is boundary-admissible, so $\Lcal^B\le\Lcal$.

For the reverse comparison, take $\varepsilon>0$ and a boundary-admissible finite polygonal near-minimizer costing at most $\Lcal^B+\varepsilon$. Discard all free boundary arcs and retain its paid interior arcs, with their original traversal multiplicities. Form the finite multigraph by putting vertices at arc endpoints, self-intersections, perimeter intersections, and stops. If no free boundary arcs were removed and the original route was closed, keep it unchanged (this includes a wholly interior closed route). Otherwise each remaining component meets $\partial Q$: every maximal interior excursion has an incidence with the perimeter. Interior vertices have even degree; odd-degree vertices can occur only on $\partial Q$ after deleting the free arcs.

Add two complete perimeter copies, costing $8\lambda$, to connect every remaining component. These copies add degree four at each perimeter vertex and therefore do not by themselves repair parity. In cyclic order around $\partial Q$, list the odd vertices as $v_1,\ldots,v_{2m}$. For $j=1,\ldots,m$, add the perimeter arc from $v_{2j-1}$ to $v_{2j}$. These disjoint interior arcs have total length at most $4\lambda$. Each odd vertex gains degree one, while every other vertex gains an even number of additional edges. The connected finite multigraph is then Eulerian, and its closed Euler tour visits all original stops with the original paid multiplicities. A boundary-only solution with no interior arcs has no non-exempt demands, so the corridor alone suffices. Hence there is an ordinary closed route through the original stops costing at most $\Lcal^B+\varepsilon+12\lambda$.

If $\lambda\ge2r$, use horizontal rows at $y=r/2$ and $y=\lambda-r/2$ and vertical rows at $x=r/2$ and $x=\lambda-r/2$. Every row has stops at both endpoints and consecutive gaps at most $r$ (not $2r$). Each strip point is at $\ell_1$ distance at most $r$ from a stop: transverse and longitudinal offsets are both at most $r/2$. Four rows use $O(\lambda/r)$ stops and $O(\lambda)$ paid travel; corner overlap affects only constants. Splicing the row tour into the Euler tour gives an $O(\lambda)$ connection, for an additional $O((1+a/r)\lambda)$ cost. All constants are independent of the excursion count. Letting $\varepsilon\downarrow0$ proves the required $O(\lambda)$ repair at such windows.

If $\lambda<2r$, all demands are exempt and $\Lcal^B=0$. Partition $Q(\lambda)$ into at most nine cells of side at most $r$. Their centres give at most nine stops, with a bounded tour, so $\Lcal\le9a+O(\lambda)$. Thus the same $\lambda+r$ comparison holds with a constant depending continuously on $(r,a)$.

\emph{Window monotonicity.} First, if $x\in Q_1\subseteq Q_2$, then $\dd(x,\partial Q_1)\le\dd(x,\partial Q_2)$: a nearest $z_2\in\partial Q_2$ lies outside $\operatorname{int}Q_1$, so the segment from $x$ to $z_2$ exits $Q_1$ at some $z_1\in\partial Q_1$. Therefore a demand non-exempt in $Q_1$ is non-exempt in $Q_2$ and is covered by the $Q_2$ solution. If it were covered from $y\notin Q_1$, a shortest path from $x$ to $y$ would cross $\partial Q_1$, making it exempt in $Q_1$. Otherwise the covering stop lies in $Q_1$. Restrict a $Q_2$ solution, drop outside stops, and rejoin excursions freely on $\partial Q_1$. Coverage of every non-exempt demand is preserved, and paid length cannot increase. Pass to the infimum.
\end{proof}

\subsubsection{The fixed-radius thermodynamic limit}

\begin{lemma}[Mean limit]\label{lem:mean}
The limit $\mu(r,a)=\lim_{\lambda\to\infty}\Phi_{r,a}(\lambda)/\lambda^2$ exists and lies in $(0,\infty)$.
\end{lemma}
\begin{proof}
By (\ref{eq:subadd}) in four dyadic cells,
$\Phi_{r,a}(2\lambda)\le4\Phi_{r,a}(\lambda)+C\lambda$.
Thus $\bar\Phi(\lambda):=\Phi_{r,a}(\lambda)/\lambda^2$ satisfies $\bar\Phi(2^{j+1})-\bar\Phi(2^j)\le C2^{-j}$. Hence $\limsup_j\bar\Phi(2^j)\le\liminf_i\bar\Phi(2^i)$, so the dyadic limit $\mu$ exists. It is positive by Lemma~\ref{lem:positive} and finite by (\ref{eq:ui}).

To pass to all real $\lambda$, fix $t\ge1$ and take $m=\lceil\lambda/t\rceil$. Partition $Q(\lambda)$ into an $m\times m$ grid of side $\lambda/m\le t$. By (\ref{eq:subadd}), stationarity, and monotonicity,
\begin{equation}\label{eq:tile}
\Phi_{r,a}(\lambda)\le m^2\Phi_{r,a}(t)+Cm\lambda.
\end{equation}
Since $m/\lambda\to1/t$, this gives $\limsup_{\lambda\to\infty}\bar\Phi(\lambda)\le\bar\Phi(t)+C/t$, and taking $t=2^j$ gives $\limsup\bar\Phi\le\mu$. Conversely, taking $\lambda=2^j$ in (\ref{eq:tile}) gives $\mu\le\bar\Phi(t)+C/t$, hence $\bar\Phi(t)\ge\mu-C/t$ and $\liminf\bar\Phi\ge\mu$.
\end{proof}

\begin{lemma}[Strong fixed-radius convergence]\label{lem:strong}
Almost surely and in $L^1$,
\begin{equation}\label{eq:strong}
\lambda^{-2}\Lcal_{r,a}(\Pcal\cap Q(\lambda);Q(\lambda))\longrightarrow\mu(r,a).
\end{equation}
At fixed intensity $\rho>0$ the corresponding limit is
\[
\lambda^{-2}\Lcal_{r,a}(\Pcal_\rho\cap Q(\lambda);Q(\lambda))\longrightarrow
\sqrt\rho\,\mu(\sqrt\rho\,r,\sqrt\rho\,a)
\]
almost surely and in $L^1$; retaining unit-intensity $\mu(r,a)$ would be dimensionally incorrect.
\end{lemma}

\begin{proof}
Abbreviate $\Lcal(Q'):=\Lcal_{r,a}(\Pcal\cap Q';Q')$ and $\Lcal^B(Q'):=\Lcal^B_{r,a}(\Pcal\cap Q';Q')$. Let $J\ge1$ be an integer and $M=mJ$. Partition $Q(M)$ into $m^2$ translates $Q_i$ of $Q(J)$. The cell variables $\Lcal(Q_i)$ and $\Lcal^B(Q_i)$ are IID copies of $\Lcal(Q(J))$ and $\Lcal^B(Q(J))$ with finite first moments. By (\ref{eq:subadd}), (\ref{eq:super}), and $\Lcal^B\le\Lcal$,
\[
\frac1{m^2}\sum_i\frac{\Lcal^B(Q_i)}{J^2}
 \le\frac{\Lcal(Q(M))}{M^2}
 \le\frac1{m^2}\sum_i\frac{\Lcal(Q_i)}{J^2}+\frac CJ.
\]
Kolmogorov's strong law gives, on a single exceptional-free event per $J$,
\[
\frac{\E\Lcal^B(Q(J))}{J^2}
 \le\liminf_{M\to\infty}\frac{\Lcal(Q(M))}{M^2}
 \le\limsup_{M\to\infty}\frac{\Lcal(Q(M))}{M^2}
 \le\frac{\E\Lcal(Q(J))}{J^2}+\frac CJ,\qquad M=mJ.
\]
For an arbitrary integer $M$, put $j=\lfloor M/J\rfloor$. Ordinary window monotonicity yields
\[
\frac{\Lcal(Q(jJ))}{(j+1)^2J^2}\le\frac{\Lcal(Q(M))}{M^2}
 \le\frac{\Lcal(Q((j+1)J))}{j^2J^2}.
\]
Applying the multigrid inequalities as $j\to\infty$ transfers the same bounds to the full integer-sequence liminf and limsup. Lemma~\ref{lem:mean} and (\ref{eq:repair}) show that both endpoint expectations approach $\mu$ as $J\to\infty$. Taking the intersection of the countable exceptional events gives (\ref{eq:strong}) along integers.

Finally, for integer $m\le\lambda<m+1$, monotonicity of the demand set gives
\[
\frac{\Lcal(Q(m))}{(m+1)^2}\le\frac{\Lcal(Q(\lambda))}{\lambda^2}
 \le\frac{\Lcal(Q(m+1))}{m^2}.
\]
Both sides converge to $\mu$ almost surely. Uniform integrability from (\ref{eq:ui}) upgrades this to $L^1$ convergence. The proof at any other intensity uses the expected count scaled by that intensity and the dilation displayed in the lemma statement.
\end{proof}

\subsubsection{Intensity continuity and varying radii}

For $\rho>0$, let $\Pcal_\rho$ be an intensity-$\rho$ Poisson process and define
\[
H_\kappa(\rho):=\lim_{\Lambda\to\infty}\Lambda^{-2}
 \E\Lcal_{1,\kappa}(\Pcal_\rho\cap Q(\Lambda);Q(\Lambda)),
\]
whose existence follows from Lemmas~\ref{lem:mean} and~\ref{lem:strong}.

\begin{lemma}[Intensity stability]\label{lem:intensity}
For $0<\rho<\rho'$ and $\Delta\rho=\rho'-\rho$,
\begin{equation}\label{eq:intensity}
0\le H_\kappa(\rho')-H_\kappa(\rho)\le C\sqrt{\Delta\rho}+\kappa\,\Delta\rho.
\end{equation}
Consequently $H_\kappa$ is continuous on $(0,\infty)$, and exact dilation gives
\begin{equation}\label{eq:dilate}
H_\kappa(\rho)=\sqrt\rho\;\mu(\sqrt\rho,\kappa\sqrt\rho),
\qquad \mu(r,\kappa r)=H_\kappa(r^2)/r.
\end{equation}
\end{lemma}
\begin{proof}
Nest $\Pcal_\rho$ inside $\Pcal_{\rho'}$, with an independent intensity-$\Delta\rho$ increment $F'_\Lambda$ in $Q(\Lambda)$. By (\ref{eq:insertion}),
\[
\E\Delta\Lcal_\Lambda\le C\Lambda\E\sqrt{|F'_\Lambda|}
 +\kappa\E|F'_\Lambda|+C(\Lambda+1).
\]
Jensen and $\E|F'_\Lambda|=\Delta\rho\,\Lambda^2$ prove (\ref{eq:intensity}). Contracting by $1/\sqrt\rho$ and applying Lemma~\ref{lem:scaling} verifies (\ref{eq:dilate}).
\end{proof}

\begin{lemma}[Variable-radius Poisson limit]\label{lem:radius}
If $r_n\to r>0$ and $\Lambda_n=\sqrt n/r_n$, then
\begin{equation}\label{eq:Z}
Z_n:=\frac1n\Lcal_{r_n,\kappa r_n}(\Pcal\cap Q(\sqrt n);Q(\sqrt n))
 =\frac1{r_n\Lambda_n^2}\Lcal_{1,\kappa}
 (\Pcal_{r_n^2}\cap Q(\Lambda_n);Q(\Lambda_n))
 \longrightarrow\mu(r,\kappa r)
\end{equation}
almost surely.
\end{lemma}

\begin{proof}
The identity in (\ref{eq:Z}) is exact dilation; the factor $1/r_n$ is already present. Put $\rho=r^2$ and leave the prefactor unchanged in the frozen-intensity variable $\widetilde Z_n=(r_n\Lambda_n^2)^{-1}\Lcal_{1,\kappa}(\Pcal_\rho\cap Q(\Lambda_n);Q(\Lambda_n))$. Lemma~\ref{lem:strong} and (\ref{eq:dilate}) give $\widetilde Z_n\to H_\kappa(\rho)/r=\mu(r,\kappa r)$ almost surely.

Let $r_*^2=\sup_nr_n^2<\infty$. On one probability space, put a single intensity-$r_*^2$ Poisson process on $\R^2$ with independent $U(0,1)$ labels. For $\xi\le r_*^2$, retain points with label $\le\xi/r_*^2$, giving nested samples consistently for all $n$. Compare the $r_n^2$ and $\rho$ samples on the same window $Q(\Lambda_n)$. Their symmetric-difference count $|F'_n|$ is Poisson with
\[
m_n:=|r_n^2-\rho|\Lambda_n^2=n|r_n^2-\rho|/r_n^2=o(n).
\]
By (\ref{eq:insertion}),
\begin{equation}\label{eq:radiusdiff}
|Z_n-\widetilde Z_n|
 \le\frac1{r_n\Lambda_n^2}
 \left(C\Lambda_n\sqrt{|F'_n|}+\kappa|F'_n|+C(\Lambda_n+1)\right).
\end{equation}
For $u=n^{2/3}$, Chernoff for a Poisson count yields
\[
\Pr(|F'_n|\ge2m_n+u)
 \le\exp\!\left(-\frac{(m_n+u)^2}{2(2m_n+u)}\right).
\]
The exponent $(m+u)^2/(2(2m+u))$ is increasing in $m$ and is at least $u/4$. Hence the bad probabilities are summable. On their complement, (\ref{eq:radiusdiff}) tends to zero. Summing over $n$ proves the stated almost-sure result.
\end{proof}

\subsubsection{Binomial demand and complete convergence}

\paragraph{Mean de-Poissonization and local sensitivity.}

Let $Z_n$ be as in Lemma~\ref{lem:radius}. The own-stop bound makes the normalized $Z_n$ uniformly integrable, hence $\E Z_n\to\mu(r,\kappa r)$. Let $N_n\sim\operatorname{Poisson}(n)$ count that reference process in $Q(\sqrt n)$ and set $D_n=|N_n-n|$. If $N_n\ge n$, delete $D_n$ uniformly chosen points; if $N_n<n$, add $D_n$ independent uniform points. The resulting point law is exactly $n$ IID uniform points in $Q(\sqrt n)$. Call the normalized cost $Y_n$. By (\ref{eq:insertion}),
\[
\E|Y_n-Z_n|
 \le n^{-1}\left(C\sqrt n\;\E\sqrt{D_n}+\kappa r_n\E D_n+C(\sqrt n+r_n)\right).
\]
Using $\E D_n\le\sqrt n$ and $\E\sqrt{D_n}\le n^{1/4}$ gives
\begin{equation}\label{eq:meancouple}
\E|Y_n-Z_n|=O(n^{-1/4}),
\qquad \E Y_n\longrightarrow\mu(r,\kappa r).
\end{equation}

\begin{lemma}[Local replacement]\label{lem:replacement}
Let $F\ne\varnothing$ be a finite base set and $x,y$ possible additional demands, with nearest base points $z_x,z_y$. Under fixed $r,a$,
\begin{equation}\label{eq:localmax}
|\Lcal(F\cup\{x\})-\Lcal(F\cup\{y\})|
 \le a+2r+2\max\{\dd(x,z_x),\dd(y,z_y)\}.
\end{equation}
\end{lemma}
\begin{proof}
Start with an optimum on $F\cup\{y\}$. A base demand $z_x$ is covered by a stop $s_x$ on its tour with $\dd(z_x,s_x)\le r$. Adding a dedicated stop at $x$ and inserting it near $s_x$ costs at most
$B_x:=a+2r+2\dd(x,z_x)$. It is feasible on $F\cup\{x,y\}$. By monotonicity,
$\Lcal(F\cup\{x\})\le \Lcal(F\cup\{x,y\})\le \Lcal(F\cup\{y\})+B_x$. Exchanging $x$ and $y$ gives $\Lcal(F\cup\{y\})\le \Lcal(F\cup\{x,y\})\le \Lcal(F\cup\{x\})+B_y$, where $B_y=a+2r+2\dd(y,z_y)$. Thus $|\Lcal(F\cup\{x\})-\Lcal(F\cup\{y\})|\le\max(B_x,B_y)$.
\end{proof}

\paragraph{Fourth moments and almost-sure convergence.}

\begin{lemma}[A summable fourth-moment tail]\label{lem:fourth}
For large $n$, $\E\Delta_i^4=O((\log n)^2/n^4)$ uniformly in $i$, where $\Delta_i$ are the increments of the Doob martingale generated by $Y_n$. Consequently,
\[
\Pr(|Y_n-\E Y_n|>\varepsilon)
 =O\!\left(\frac{(\log n)^2}{\varepsilon^4n^2}\right),\qquad \varepsilon>0.
\]
\end{lemma}

\begin{proof}
Take $h_n=\sqrt{24\log n}$. Choose an exact $m\times m$ grid with cell side $\sqrt n/m\in[h_n/2,h_n]$. Each cell has area at least $h_n^2/4$ and $\ell_1$ diameter at most $2h_n$. Fix one coordinate and an alternate point. The other $n-1$ points miss its cell with probability at most
$(1-h_n^2/(4n))^{n-1}\le e^{-h_n^2/8}$. Union over the two configurations bounds the failure probability by $p_n=2ne^{-h_n^2/8}=2n^{-2}$.

On the good event both configurations have a nearest base point at distance at most $2h_n$. By (\ref{eq:localmax}), normalized sensitivity is at most $(\kappa r_n+2r_n+4h_n)/n$. Off it, two applications of (\ref{eq:insertion}) give a coarser normalized bound $2(\kappa r_n+2C\sqrt n)/n$. Therefore, conditionally and then unconditionally, Jensen's inequality gives
\[
\E\Delta_i^4
 \le\left(\frac{\kappa r_n+2r_n+4h_n}{n}\right)^4
 +p_n\left(\frac{2\kappa r_n+4C\sqrt n}{n}\right)^4
 =O\!\left(\frac{(\log n)^2}{n^4}\right).
\]

Here $(\log n)^2$ accounts for $h_n^4=(24\log n)^2$ and the tiny exceptional contribution. More precisely, let $\mathcal F_i=\sigma(X_1,\dots,X_i)$ for the coordinate sequence $X=(X_1,\dots,X_n)$. Given an independent copy $X_i'$ and $X^{(i)}$ obtained by replacing coordinate $i$ with $X_i'$, define
\[
\Delta_i=\E[Y_n(X)-Y_n(X^{(i)})\mid\mathcal F_i],
\]
so $M_n:=\sum_{i=1}^n\Delta_i=Y_n-\E Y_n$. Conditional Jensen gives $\E\Delta_i^4\le\E[(Y_n(X)-Y_n(X^{(i)}))^4]$, and the good/bad-cell sensitivity estimates above apply to the right side. Now set $\sigma_i=(\E\Delta_i^4)^{1/4}$, $\Sigma_n=\sum_i\sigma_i^4$, and $V_i=\E[\Delta_i^2\mid\mathcal F_{i-1}]$. The fourth-order martingale Rosenthal inequality \citep{ChowTeicher97} states
\[
\E M_n^4\le C_R\left(\E\Big(\sum_iV_i\Big)^2+\Sigma_n\right),
\]
with an absolute $C_R$. Conditional Jensen gives $\E V_i^2\le \sigma_i^4$, hence $\E(V_iV_j)\le \sigma_i^2\sigma_j^2$ and
\[
\E\Big(\sum_iV_i\Big)^2
 \le\sum_i \sigma_i^4+2\sum_{i<j}\sigma_i^2\sigma_j^2
 \le\Big(\sum_i \sigma_i^2\Big)^2\le n\Sigma_n.
\]
Therefore $\E M_n^4\le C_R(n\Sigma_n+\Sigma_n)\le2C_Rn\Sigma_n=O((\log n)^2/n^2)$. Chebyshev's fourth-moment inequality finishes the proof.
\end{proof}

\begin{proof}[Proof of Theorem~\ref{thm:main}, completed]
The bound in Lemma~\ref{lem:fourth} is summable in $n$. With (\ref{eq:meancouple}), Borel--Cantelli establishes \emph{complete convergence} of $Y_n$ to $\mu(r,\kappa r)$. This conclusion uses only the binomial marginal at each $n$, not independence across $n$, so it applies to the original stream $X_1,\dots,X_n$. Complete convergence is stronger than almost-sure convergence; the own-stop bound again upgrades the result to expectation convergence.

Finally, Lemma~\ref{lem:scaling} with $r_n=c_n\sqrt{n/A}\to\sqrt\gamma$ gives
\[
\frac{L_n}{\sqrt{An}}
 =\frac1n\Lcal_{r_n,\kappa r_n}(\tilde X_1,\dots,\tilde X_n;Q(\sqrt n))
 \longrightarrow\mu(\sqrt\gamma,\kappa\sqrt\gamma),
\]
in expectation and almost surely. The limit is finite and positive by Lemma~\ref{lem:mean}.
\end{proof}

\subsection{Proof of Proposition~\ref{prop:sparse}}
Work in the blown-up picture with $r=\sqrt\gamma\to0$, $a=\kappa r$, unit density. \emph{Upper:} own-stop gives $\mu\le\beta_1+\kappa r$ (BHH for the TSP term). \emph{Lower:} from any feasible $(S,T)$, construct a TSP tour on the demands by detouring from each demand's covering stop to the demand and back, at cost $\le2r$ per demand: $\len(T)\ge\TSP-2rN$, so the length term has density $\ge\beta_1-2r$. Independently, every demand whose nearest neighbor is farther than $2r$ requires a private stop (no stop can cover it together with another demand); such points have density $e^{-8r^2}$ (the $\ell_1$ ball of radius $2r$ has area $8r^2$), so the stop-cost term has density $\ge\kappa r\,e^{-8r^2}$. Adding the two summands and substituting $r=\sqrt\gamma$ yields \eqref{eq:sparse}; the expansion of $e^{-8r^2}$ gives the $O(\gamma^{3/2})$ remainder. For $\kappa>2$, the lower bound exceeds $\beta_1$ for sufficiently small $\gamma$, while Proposition~\ref{prop:dense} gives decay to zero at the dense end; global non-monotonicity follows. For $\kappa<2$ the lower and upper bounds straddle $\beta_1$, so no $\Theta(r)$ conclusion follows without a separate consolidation estimate. No stronger local-monotonicity assertion is used. \qed

\subsection{Proof of Proposition~\ref{prop:dense}}
Throughout $r=\sqrt\gamma$ and $a=\kappa r$.

\emph{Upper bound.} Fix $0<d<2r$ and put $w=2r-d/2$. On a large square, make vertical serpentine traversals separated by $w$. Put stops at longitudinal spacing $d$ on each traversal and shift stops on alternate traversals by $d/2$, with endpoint corrections. For any point between adjacent traversals, choose bracketing stops below and above it on opposite traversals. Their horizontal separation is at most $w$ and longitudinal separation at most $d/2$. Since the point lies in the coordinate rectangle between them, the sum of its two $\ell_1$ distances to these stops equals the stops' mutual distance, at most $w+d/2=2r$. One distance is therefore at most $r$, so the whole window is covered. The path length and stop count are asymptotic to $\lambda^2/w$ and $\lambda^2/(wd)$, respectively; endpoint travel and closing the path cost only $O(\lambda)$.

Set $w=\eta r$, so $d=2r(2-\eta)$. With $a=\kappa r$, the limiting cost density is
\[
\frac1r\left[\frac1\eta+\frac{\kappa}{2\eta(2-\eta)}\right].
\]
Minimizing over $0<\eta<2$ gives $r\mu(r,\kappa r)\le g(\kappa/2)$ for every fixed $r>0$.

\emph{Lower bound.} Fix $\varepsilon\in(0,1)$ and let $\mathcal D_\varepsilon$ be the locations in the window within $\ell_1$ distance $\varepsilon r$ of some demand. Fubini and the void probability give
\[
\E|\mathcal D_\varepsilon|=(1-e^{-2\varepsilon^2r^2})\lambda^2.
\]
For any feasible solution, put $r_\varepsilon=(1+\varepsilon)r$ and $k=|S|$. Write $B_{r_\varepsilon}(x):=\{y\in\R^2:\dd(x,y)\le r_\varepsilon\}$ for the closed $\ell_1$ ball of radius $r_\varepsilon$. Every point of $\mathcal D_\varepsilon$ lies in $B_{r_\varepsilon}(y)$ for some stop $y\in S$. Order the stops as visited on the closed tour, let $d_i$ be consecutive center distances (including the closing distance), and let $L_T=\sum_i d_i\le\len(T)$. Delete one tour edge to view this order as an open path; coverage is unchanged.

For two radius-$r_\varepsilon$ diamonds at center distance $d$, define
\[
f_{r_\varepsilon}(d)=\begin{cases}d(2r_\varepsilon-d/2),&0<d<2r_\varepsilon,\\2r_\varepsilon^2,&d\ge2r_\varepsilon.\end{cases}
\]
Axial center displacement minimizes their intersection: after symmetries, for displacement $(u,u')$ with $u\ge u'\ge0$, every point of $B_{r_\varepsilon}(0)\cap B_{r_\varepsilon}((u+u',0))$ belongs to $B_{r_\varepsilon}((u,u'))$; if $x\le u$ use $|x-u|+|y-u'|\le|x-u-u'|+|y|$, and if $x>u$ use $|x-u|+|y-u'|\le|x|+|y|$. The axial intersection is a radius-$(r_\varepsilon-d/2)$ diamond, so the second ball's newly covered area is at most $f_{r_\varepsilon}(d)$, with the cap understood for $d\ge2r_\varepsilon$. The function $f_{r_\varepsilon}$ is nondecreasing and concave. Starting with the first stop ball and adding subsequent coverage increments therefore gives
\[
D':=|\mathcal D_\varepsilon|-2r_\varepsilon^2\le\sum_i f_{r_\varepsilon}(d_i)
\le k f_{r_\varepsilon}(L_T/k),
\]
when the left side is positive. Minimizing $L_T+ak$ subject to this relaxed inequality yields the pointwise bound
\[
\len(T)+a|S|\ge D'\frac{g(a/(2r_\varepsilon))}{r_\varepsilon}.
\]
Indeed, put $\bar d=L_T/k$ and $t=a/(2r_\varepsilon)$. If $\bar d<2r_\varepsilon$, then $D'\le L_T(2r_\varepsilon-\bar d/2)$ and
\[
L_T+ak=L_T(1+a/\bar d)
\ge D'\frac{1+a/\bar d}{2r_\varepsilon-\bar d/2}
\ge D'\frac{g(t)}{r_\varepsilon},
\]
using $\eta=2-\bar d/(2r_\varepsilon)$. If $\bar d\ge2r_\varepsilon$, then $D'\le2r_\varepsilon^2k$ and
\[
L_T+ak\ge D'\left(\frac1{r_\varepsilon}+\frac{a}{2r_\varepsilon^2}\right)
=D'\frac{1+t}{r_\varepsilon}\ge D'\frac{g(t)}{r_\varepsilon}.
\]
Taking expectations and passing to $\lambda\to\infty$ gives
\[
r\mu(r,\kappa r)\ge(1-e^{-2\varepsilon^2r^2})
\frac{g(\kappa/[2(1+\varepsilon)])}{1+\varepsilon}.
\]
Now let $r\to\infty$ and only afterwards $\varepsilon\to0$. Continuity of $g$ gives $\liminf r\mu(r,\kappa r)\ge g(\kappa/2)$. Together with the construction this proves \eqref{eq:dense}. The order of limits is $\lambda\to\infty$, then $r\to\infty$, then $\varepsilon\to0$. The zero-price case gives $G(0)=1/2$ directly. The geometric trade-off and matching path are those of \citet{ZengChopraSmilowitz19}; the argument above includes the random-area and closed-tour/open-path steps needed in our setting. \qed

\subsection{Proof of Theorem~\ref{thm:nonuniform}}\label{app:nonuniform}
By assumption, $\delta$ is almost-everywhere continuous and Riemann-integrable on the compact region $R$, $|\partial R|=0$, and $0<\delta_{\min}\le\delta(x)\le\delta_{\max}<\infty$ on $R$. Fix $h,\varepsilon>0$ and tile a bounding square $Q\supset R$ by cells $\{Q_i\}$ of side $h$. Riemann integrability implies that, for sufficiently small $h$, a subset $\mathcal G$ of good interior cells $Q_i\subset R$ ($i\in\mathcal G$) with $\delta_i^+-\delta_i^-\le\varepsilon$, where $\delta_i^-=\inf_{Q_i}\delta$ and $\delta_i^+=\sup_{Q_i}\delta$, covers $R$ up to an exceptional set $E$ with $|E|\le\varepsilon$.

First consider a Poisson process $\Pcal_n$ of intensity $n\delta(\cdot)$ on $R$. On each good cell, thinning and superposition give homogeneous Poisson processes $\Pcal_i^{(1)}$ and $\Pcal_i^{(2)}$, of intensities $n\delta_i^-$ and $n\delta_i^+$, coupled by
\[
\Pcal_i^{(1)}\subseteq\Pcal_n\cap Q_i\subseteq\Pcal_i^{(2)} .
\]
For the upper estimate, partition subadditivity from Lemma~\ref{lem:partition} and global smoothness give
\[
\Lcal_{c_n,\kappa c_n}(\Pcal_n;Q)
\le\sum_{i\in\mathcal G}\Lcal_{c_n,\kappa c_n}(\Pcal_i^{(2)};Q_i)
+\Lcal_{c_n,\kappa c_n}(\Pcal_n\cap E;Q)+Ch^{-1}.
\]
Set $m_E=\int_E\delta(x)\,dx$. The sum of exceptional-cell optima cannot simply be replaced by one unrestricted local optimum. Instead, begin with one own-stop TSP tour over all exceptional demands, cut and clamp its excursions into the exceptional cells, and reconnect them. Retaining an own stop at every exceptional demand preserves coverage and stop count, while reconnection costs $O(h^{-1})$ for the fixed grid. This gives the feasible global estimate
\[
\Lcal_{c_n,\kappa c_n}(\Pcal_n\cap E;Q)
\le \TSP(\Pcal_n\cap E)+\kappa c_n|\Pcal_n\cap E|+O(h^{-1}).
\]
Because $|\Pcal_n\cap E|/n\to m_E\le\delta_{\max}\varepsilon$ almost surely and in $L^1$, smoothness gives
\begin{equation}\label{eq:exceptional}
\limsup_{n\to\infty}n^{-1/2}
\Lcal_{c_n,\kappa c_n}(\Pcal_n\cap E;Q)
\le C'\sqrt{m_E}+\kappa\sqrt{\gamma_0}\,m_E
\end{equation}
almost surely, with the empty-region convention implicit. Both terms vanish as $m_E\to0$ at fixed $\kappa,\gamma_0$. Taking expectations gives the analogous estimate in mean.

On every fixed good cell, Theorem~\ref{thm:main} applies at intensity $n\delta_i^\pm$ and local dimensionless parameter $\gamma_0\delta_i^\pm$. Both the almost-sure and the exact dilation/scaling statements are needed as $c_n$ varies. Hence
\[
n^{-1/2}\Lcal_{c_n,\kappa c_n}(\Pcal_i^{(2)};Q_i)
\longrightarrow h^2\sqrt{\delta_i^+}\,
\varphi_\kappa(\gamma_0\delta_i^+),
\qquad
n^{-1/2}\Lcal_{c_n,\kappa c_n}(\Pcal_i^{(1)};Q_i)
\longrightarrow h^2\sqrt{\delta_i^-}\,
\varphi_\kappa(\gamma_0\delta_i^-),
\]
almost surely and in $L^1$.

For the lower estimate, superadditivity of the single-route boundary functional and monotonicity inside the good cells yield
\[
\Lcal_{c_n,\kappa c_n}(\Pcal_n;Q)
\ge\sum_{i\in\mathcal G}\Lcal^B_{c_n,\kappa c_n}(\Pcal_i^{(1)};Q_i)
\ge\sum_{i\in\mathcal G}\Lcal_{c_n,\kappa c_n}(\Pcal_i^{(1)};Q_i)
-o(\sqrt n).
\]
For each fixed cell, the boundary comparison in Appendix~\ref{app:main} gives a physical repair cost of order $(1+\kappa)(h+c_n)$. Since $c_n\to0$, this is $o(\sqrt n)$ for that cell, and there are finitely many good cells. Equivalently, at each fixed dilation scale the corridor radius stays bounded while the normalized cell side grows; the error is therefore of smaller order than the cell's normalized total cost.

Let $n\to\infty$ for a fixed grid. Choose an explicit sequence $\varepsilon_j\downarrow0$, then choose $h_j>0$ small enough that the good cells cover $R$ up to omitted area at most $\varepsilon_j$, and intersect the resulting countably many almost-sure events. No arbitrary joint path $(h,\varepsilon)\to(0,0)$ is needed. The exceptional bound \eqref{eq:exceptional} vanishes and the two Riemann sums converge to the target integral in \eqref{eq:nonuniform}. Uniform continuity of $\varphi_\kappa$ on $[\gamma_0\delta_{\min},\gamma_0\delta_{\max}]$ gives the pinch.

Finally, couple the Poissonized sample to the binomial sample $F_n=\{X_1,\ldots,X_n\}$ for each $n$ by adding or deleting $D_n=|N_n-n|$ independent points from $\delta$, where $N_n=|\Pcal_n|\sim\operatorname{Poisson}(n)$. Insertion/deletion smoothness must include both stop cost and splicing terms: there is $C_\ell$ such that
\begin{equation}\label{eq:nonuniformcoupling}
n^{-1/2}\left|\Lcal_{c_n,\kappa c_n}(F_n;Q)
-\Lcal_{c_n,\kappa c_n}(\Pcal_n;Q)\right|
\le C_\ell\sqrt{\frac{D_n}{n}}
+\frac{C_\ell(\diam Q+c_n)}{\sqrt n}
+\frac{\kappa c_nD_n}{\sqrt n}.
\end{equation}
Almost surely $D_n/n\to0$ and $c_nD_n/\sqrt n=(c_n\sqrt n)(D_n/n)\to0$, so the right side vanishes in probability. In expectation its three terms are $O(n^{-1/4})$, $O(n^{-1/2})$, and $O(c_nn^{-1/4})$, respectively, using $\E D_n\le\sqrt n$ and Jensen. Hence the normalized costs agree asymptotically in expectation and in probability.

These are separate marginal couplings for different $n$. They do not, by themselves, transfer almost-sure convergence from the Poissonized sequence to the prescribed nested binomial stream. A complete-convergence or joint-coupling argument would be required for that stronger conclusion. Thus the repaired proof establishes exactly the expectation and in-probability modes stated in Theorem~\ref{thm:nonuniform}. \qed

\subsection{Justification of Remark~\ref{rem:lexmin}}\label{app:lexmin}
In the dense limit, $\ell_1$ balls of radius $r$ and area $2r^2$ require at least $(1-o(1))\lambda^2/(2r^2)$ stops to cover $[0,\lambda]^2$ up to a vanishing fraction. The canonical diamond-lattice tiling attains this covering density \citep{ZengChopraSmilowitz19}, and its centers have pairwise $\ell_1$ distance at least $2r$. Every tour through its $k=(1+o(1))\lambda^2/(2r^2)$ stops therefore has length at least $2rk=(1+o(1))\lambda^2/r$; a serpentine traversal achieves that order and asymptotic coefficient. By Proposition~\ref{prop:dense} with $\kappa=0$, the jointly optimized construction achieves $(1+o(1))\lambda^2/(2r)$, half the canonical minimum-stop tour length.

The qualifier \emph{canonical} is necessary. Extending the lower bound to arbitrary $(1+o(1))$-minimum covers would require a quantitative stability estimate ensuring that all but $o(k)$ centers remain $2r(1-o(1))$-separated. That extension is not asserted here. \qed

\end{document}